\documentclass[11pt,journal,onecolumn]{IEEEtran}

\usepackage[english]{babel}
\usepackage{amsmath}
\usepackage{amssymb}
\usepackage{array}
\usepackage{graphicx}
\usepackage{subcaption}
\usepackage[colorlinks=true, allcolors=blue]{hyperref}
\usepackage{pgfplots}
\usepackage{booktabs}
\usepackage{pgfplotstable}
\pgfplotsset{compat=1.18}
\usepackage{enumitem}
\usepackage{cleveref}
\crefname{figure}{Fig.}{Figs.}
\Crefname{figure}{Fig.}{Figs.}
\crefname{subfigure}{Fig.}{Figs.}
\Crefname{subfigure}{Fig.}{Figs.}
\crefname{table}{Table}{Tables}
\Crefname{table}{Table}{Tables}
\crefname{section}{Section}{Sections}
\Crefname{section}{Section}{Sections}
\crefname{subsection}{Section}{Sections}
\Crefname{subsection}{Section}{Sections}
\crefname{subsubsection}{Section}{Sections}
\Crefname{subsubsection}{Section}{Sections}
\crefname{appendix}{Appendix}{Appendices}
\Crefname{appendix}{Appendix}{Appendices}
\crefformat{equation}{(#2#1#3)}
\crefrangeformat{equation}{(#3#1#4)--(#5#2#6)}
\crefmultiformat{equation}{(#2#1#3)}{ and~(#2#1#3)}{, (#2#1#3)}{, and~(#2#1#3)}
\Crefformat{equation}{Equation~(#2#1#3)}
\Crefrangeformat{equation}{Equations~(#3#1#4)--(#5#2#6)}
\Crefmultiformat{equation}{Equations~(#2#1#3)}{ and~(#2#1#3)}{, (#2#1#3)}{, and~(#2#1#3)}
\usepackage{xstring}
\usepackage{xcolor}

\newcolumntype{C}{>{\centering\arraybackslash}m{2.5em}}

\pgfplotstableset{
      fixed zerofill,
      precision=3,
      col sep=tab,
      /pgf/number format/fixed,
      column type=r,
      every head row/.style={after row={\midrule}},
      every first column/.style={
            column type/.add={}{|}
      },
      empty cells with={---}
}

\DeclareMathOperator*{\argmin}{arg\,min}

\ifdefined\pdfinclusioncopyfonts\pdfinclusioncopyfonts=1\fi

\title{How pathlength assumptions affect chromophore mapping in hyperspectral brain imaging}

\author{
    Leon Nagel\textsuperscript{1},
    Cihan  Kezer\textsuperscript{1},
    Pietro Ricci\textsuperscript{2,3},
    Frédéric Lange\textsuperscript{4},
    Luca Giannoni\textsuperscript{4},
    Francesco S. Pavone\textsuperscript{2,3,5},
    Ilias Tachtsidis\textsuperscript{4},
    Florian Kofler\textsuperscript{6,7,8,9},
    Daniel Rueckert\textsuperscript{1,10,11},
    and Ivan Ezhov\textsuperscript{1,*} \\[1em]
    \normalsize
    \textsuperscript{1}Chair for AI in Healthcare and Medicine, Technical University of Munich (TUM) and TUM University Hospital, Germany\\
    \textsuperscript{2}Department of Physics and Astronomy, University of Florence, Italy\\
    \textsuperscript{3}European Laboratory for Non-Linear Spectroscopy, Italy\\
    \textsuperscript{4}Department of Medical Physics and Biomedical Engineering, University College London, United Kingdom\\
    \textsuperscript{5}National Institute of Optics, National Research Council, Italy\\
    \textsuperscript{6}Hertie Institute for AI in Brain Health, University of Tübingen, Germany\\
    \textsuperscript{7}AI for Image-Guided Diagnosis and Therapy, TUM School of Medicine and Health, Technical University of Munich, Germany\\
    \textsuperscript{8}Department of Quantitative Biomedicine, University of Zurich, Switzerland\\
    \textsuperscript{9}Helmholtz AI, Helmholtz Munich, Germany\\
    \textsuperscript{10}Munich Center for Machine Learning (MCML), Germany\\
    \textsuperscript{11}Department of Computing, Imperial College London, United Kingdom\\
    \textsuperscript{*}ivan.ezhov@tum.de
}

\begin{document}
\maketitle

\begin{abstract}
Chromophore mapping in hyperspectral imaging depends on how light transport models treat the mean photon pathlength. The widely used modified Beer-Lambert law (MBLL) often assumes a constant pathlength, ignoring strong wavelength and tissue dependence in reflectance geometry. Across simulated brain spectra and in vivo neurosurgical images, we compare constant, tissue-specific, and pixelwise MBLL pathlengths against nonlinear reflectance models (analytical and Monte Carlo) with self-consistent pathlengths. In simulation, a constant pathlength increases errors by more than an order of magnitude, whereas tissue-specific pathlengths bring the MBLL close to nonlinear models on non-vascular tissues. Nonlinear models require no tissue labels and improve overall accuracy, particularly in strongly absorbing vessels. In vivo, changing only the pathlength alters concentration magnitudes, tissue contrast, and even the sign of concentration changes. Code and a graphical user interface are available at \url{https://github.com/HyperProbe/SpectraFit}.
\end{abstract}

\section{Introduction}
\label{sec:introduction}
Hyperspectral imaging (HSI) acquires two-dimensional images in many narrow wavelength bands, so that every pixel of the resulting three-dimensional hypercube carries a spectrum \cite{Giannoni_2018}. As a non-invasive, non-ionizing and non-contact technique, it is used in medicine, for example for image-guided surgery, the measurement of tissue oxygenation, and cancer detection \cite{Lu_2014}.

During neurosurgery, HSI of the exposed cortex can be used to map tissue chromophores such as oxygenated and deoxygenated hemoglobin, water, lipids, and cytochrome c oxidase (CCO) \cite{Giannoni_2018,Caredda_2024b}. These maps are not measured directly. They are obtained by inverting a light transport model that relates the measured diffuse reflectance to tissue composition. The most common choice is the modified Beer-Lambert law (MBLL) \cite{Delpy_1988,Kocsis_2006}, which is linear in the chromophore concentrations and can be solved for every pixel of an image in well under a second. Its central parameter, the mean pathlength of the detected photons, is difficult to determine for camera-based reflectance imaging of the exposed cortex (\cref{sec:the_modified_beer-lambert_law}) and is therefore often set to one.

Wavelength-dependent pathlengths derived from Monte Carlo (MC) simulations have been used in camera-based imaging of the exposed cortex, for example in the spectroscopic analysis of intrinsic optical signals \cite{Kohl_2000} and in the simulation of intraoperative hyperspectral systems \cite{Caredda_2024b}. To our knowledge, however, no study has quantified how strongly the choice of pathlength shapes chromophore maps in hyperspectral imaging of the human exposed cortex, or how the MBLL compares there with nonlinear reflectance models in which the pathlength follows from the fitted optical properties.

Nonlinear models contain the pathlength as well, implicitly (\cref{sec:implicit-pathlength}), so what distinguishes the models is whether the pathlength is held fixed or is consistent with the tissue state of each pixel. We organize this study along that axis, from a constant pathlength, through tissue-specific and pixelwise pathlengths, to nonlinear models in which pathlength and optical properties are self-consistent. No single dataset covers every step: the simulated benchmark covers all steps except pixelwise pathlengths, while in vivo a case study with the differential MBLL covers the constant, single-tissue and pixelwise steps and the nonlinear models are evaluated separately (\cref{tab:model-overview}).

In this work, we
\begin{itemize}
      \item estimate wavelength-dependent pathlengths $\bar{L}_p(\lambda)$, and their scattering counterparts $\bar{L}_s(\lambda)$, for gray matter, tumor tissue and blood vessels from Monte Carlo simulations and the $\delta$-P1 approximation;
      \item quantify, on simulated spectra of known composition, how forward and backward accuracy change along this axis, from a constant to tissue-specific pathlengths in the MBLL and on to three nonlinear reflectance models with self-consistent pathlengths (the $\delta$-P1 approximation, Jacques' semi-empirical model, and an Inverse MC model based on White Monte Carlo interpolation), fitted by bounded nonlinear least squares;
      \item illustrate on an in vivo image from the HELICoiD human brain database how the intermediate steps (a constant, a uniform tissue-specific and a pixelwise pathlength) change chromophore maps obtained with a differential MBLL variant of our previous work, and check the nonlinear models on further HELICoiD images;
      \item release the source code and a standalone graphical user interface for all models.
\end{itemize}
\Cref{sec:theory} reviews light transport in tissue and the models used. \Cref{sec:solution_approach} describes the fitting procedures, datasets and metrics, \cref{sec:results} presents the results, \cref{sec:discussion} discusses them together with their limitations.

\section{Theory of Light-Matter Interaction}
\label{sec:theory}
\subsection{Absorption and Scattering in Tissue}
\label{sec:light_transport_in_biological_tissue}
In a purely absorbing medium, the attenuation of collimated light follows the Beer-Lambert law (BLL),
\begin{equation}
      \label{eq:bbl}
      A = -\log(\frac{\Phi_T}{\Phi_0}) = \mu_a L_p,
\end{equation}
where $A$ is the absorbance, $\Phi_0$ and $\Phi_T$ [Wm$^{-2}$] are the incident and transmitted intensities, $L_p$ [cm] is the pathlength and $\mu_a$ [cm$^{-1}$] is the absorption coefficient \cite{Madsen_2013a}. Throughout this work, $\log$ denotes the natural logarithm.

The absorption coefficient is the sum over all $N_c$ chromophores,
\begin{equation}
      \label{eq:total-absorption-coefficient}
\mu_a(\lambda) = \sum_i^{N_c}\tilde{\mu}_{a,i}(\lambda) c_i,
\end{equation}
with molar absorption coefficients $\tilde{\mu}_{a,i}(\lambda)$ [cm$^{-1}$mM$^{-1}$] and concentrations $c_i$ [mM].
\begin{figure}[htp]
      \centering
      \includegraphics[width=0.7\textwidth]{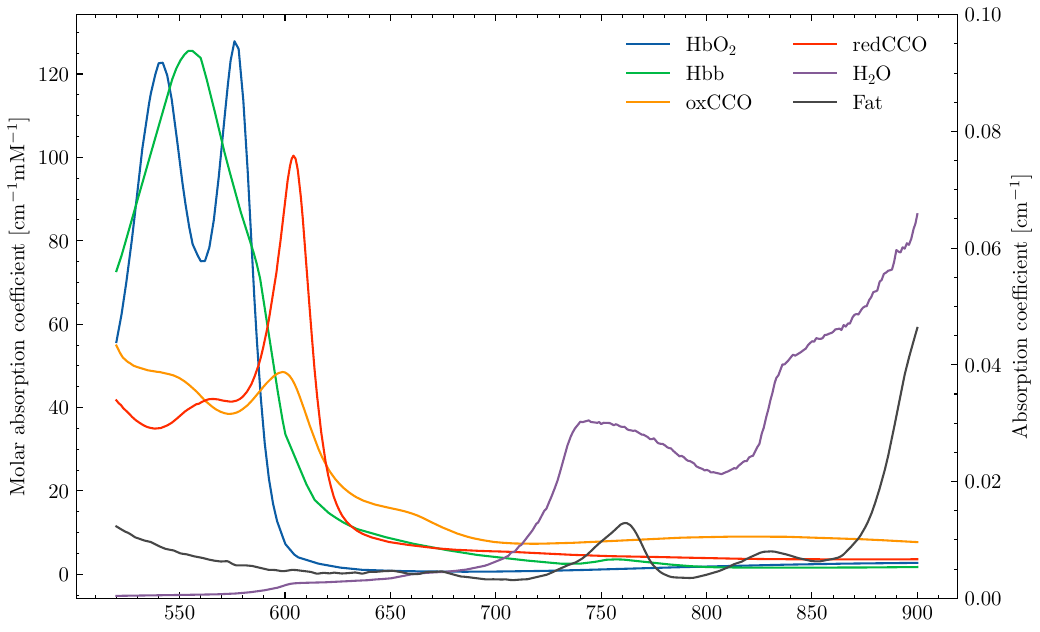}
      \caption{Absorption of chromophores used in this study. For water and fat, the absorption coefficients of a pure solution are depicted. The remaining graphs show molar absorption coefficients. Values taken from \cite{MultimodalspectroscopyUCLNIRSpectra2024}.}
      \label{fig:chromophore_absorptions}
\end{figure}
In the 400--1000\,nm range, the dominant absorbers are oxygenated/deoxygenated hemoglobin (HbO$_2$/HHb) and water; fat and oxidized/reduced cytochrome c oxidase (oxCCO/redCCO) are commonly included as well \cite{Jacques_2013, Bale_2016}. CCO, the final enzyme of the mitochondrial electron transport chain, is a marker of cellular metabolism \cite{griguerProspectiveBiomarkerStudy2022,Leadley_2023}, and its inclusion was found necessary to describe measured tissue spectra \cite{Tisdall_2008}. Its molar absorption coefficient is comparable to that of hemoglobin, and higher in the near infrared (\cref{fig:chromophore_absorptions}), but its tissue concentration is about an order of magnitude lower (\cref{tab:tissue-literature-values}). Particularly below 600\,nm, where hemoglobin absorption peaks, its estimate is therefore sensitive to model errors. For water and fat, we use volume fractions $f \in [0, 1]$ multiplied by the absorption coefficient of the pure substance [cm$^{-1}$], so that
\begin{equation}
      \label{eq:total-absorption-coefficient-explicit}
      \begin{aligned}
       \mu_a(\lambda) = &\tilde{\mu}_{a,\text{HbO}_2}(\lambda)c_{\text{HbO}_2} + \tilde{\mu}_{a,\text{HHb}}(\lambda)c_{\text{HHb}} + \tilde{\mu}_{a,\text{oxCCO}}(\lambda)c_{\text{oxCCO}} + \tilde{\mu}_{a,\text{redCCO}}(\lambda)c_{\text{redCCO}}\\
       & + \tilde{\mu}_{a,\text{H}_2\text{O}}(\lambda)f_{\text{H}_2\text{O}} + \tilde{\mu}_{a,\text{fat}}(\lambda)f_{\text{fat}}.
      \end{aligned}
\end{equation}

Scattering is described by the scattering coefficient $\mu_s$ [cm$^{-1}$], the anisotropy factor $g$ (the mean cosine of the scattering angle) and the reduced scattering coefficient $\mu_s' = \mu_s(1-g)$. In tissue, it is commonly modeled by the power law
\begin{equation}
      \label{eq:mie-scattering-coefficient}
      \mu_s(\lambda) = a (\frac{\lambda}{500})^{-b} / (1-g),
\end{equation}
where $\lambda$ is in nm, $b$ is the scattering power, and $a$ [cm$^{-1}$] is the reduced scattering coefficient at 500\,nm \cite{Jacques_2013}. For diffuse reflection, the absorbance is computed from the reflectance $R = \Phi_R/\Phi_0$, the ratio of remitted to incident intensity, as
\begin{equation}
      \label{eq:reflectance}
A = -\log(R).
\end{equation}
In scattering tissue, \cref{eq:bbl} no longer holds, and the relation between $R$ and $\mu_a$, $\mu_s$ and $g$ is described by the radiative transport equation (RTE) \cite{Wang_2012,Madsen_2013a}. We use two approximations of it: Monte Carlo simulation and the $\delta$-P1 approximation.

\subsection{Monte Carlo Simulation of Light}
\label{sec:monte_carlo_simulation_of_light}
MC methods solve the RTE numerically by tracing a large number of photon packets through the tissue \cite{Fang_2009,Wang_2000,jacquesMonteCarloModeling1995}. Each packet is launched with weight $w^0=1$. The distance $L_p^j$ to the next scattering event $j$ is sampled from an exponential distribution with rate $\mu_s$, the weight is attenuated according to the BLL, $w \leftarrow w\exp(-\mu_a L_p^j)$, and the new direction is sampled from the phase function, i.e., the probability density of scattering from direction $\hat{s}'$ into direction $\hat{s}$. We use the Henyey-Greenstein phase function
\begin{equation}
      \label{eq:hg}
      p_{\text{HG}}(\hat{s} \cdot \hat{s}') = \frac{1-g^2}{4\pi(1+g^2-2g(\hat{s} \cdot \hat{s}'))^{3/2}},
\end{equation}
whose first moment is the anisotropy factor $g$. After a simulation, the reflectance as defined in \cref{eq:reflectance} is obtained as
\begin{equation}
      \label{eq:mcs-reflectance}
      R = \frac{\sum_i^{N_p} w_i}{\sum_i^{N_p} w_{i}^0} = \frac{1}{N_p} \sum_i^{N_p} w_i,
\end{equation}
where $N_p$ is the number of launched photon packets. In this scheme (the microscopic Beer-Lambert law method, which is equivalent to other MC techniques \cite{Sassaroli_2012}), photon paths depend only on $\mu_s$. A change in $\mu_a$ therefore requires no new simulation: it suffices to store the total pathlength $L_{p, i} = \sum_{j=0}^{s_i} L_{p, i}^j$ and the number of scattering events $s_i$ of every packet $i$, and to recompute the weights as
\begin{equation}
      \label{eq:wmc}
      w_i = \exp(-\mu_a L_{p, i}).
\end{equation}
This approach, called White Monte Carlo (WMC), runs a single simulation at $\mu_a=0$ and then evaluates the reflectance for arbitrary values of $\mu_a$. We use the GPU-accelerated program MCX \cite{Fang_2009} throughout this work.

\subsection{The \texorpdfstring{$\delta$}{delta}-P1 Approximation to the RTE}
\label{sec:the_delta-p1_approximation_to_the_rte}
The most widely used analytical approximation to the RTE is the diffusion approximation (DA). We use the $\delta$-P1 approximation, a variant of the DA designed for collimated sources such as planar illumination \cite{carpRadiativeTransportDeltaP12004,spottCollimatedLightSources2000,prahlLightTransportTissue1988,starLightDosimetryOptical1988}. It expands the radiance to first order in spherical harmonics, into an isotropic fluence rate $\phi_d$ and a flux $\vec{j}$, which is accurate when scattering dominates absorption ($\mu_s' \gg \mu_a$). The phase function is replaced by the $\delta$-Eddington function, in which a fraction $f_\delta$ of scattering events is purely forward and the remaining events are described by a reduced anisotropy $g^*$. Matching the first two moments of the Henyey-Greenstein function (\cref{eq:hg}) gives $f_\delta=g^2$ and $g^* = g/(1+g)$. For a semi-infinite medium with the boundary conditions of \cite{prahlLightTransportTissue1988}, $\phi_d$ and $\vec{j}$ depend only on the depth $z$. Finally, the reflectance can be found as the outward-bound flux at the medium-air boundary, divided by the incident intensity, as
\begin{equation}
      \label{eq:delta-p1-reflectance}
      R = \frac{-\vec{j}(z) \cdot \hat{z}}{\Phi_0}\Bigr|_{z=0} = \frac{\alpha + \beta}{2\mathcal{A}},
\end{equation}
where $\alpha$ and $\beta$ depend on $\mu_a$, $\mu_s$ and $g$, and the boundary constant $\mathcal{A}$ depends on the refractive index $n$. The full expressions are given in \cref{sec:delta-p1-equations}.

\subsection{The Modified Beer-Lambert Law}
\label{sec:the_modified_beer-lambert_law}
The Modified Beer-Lambert law (MBLL) \cite{Delpy_1988} provides an expression for $A$ that is linear in $\mu_a$ and $\mu_s'$. Following \cite{Kocsis_2006}, we view it as a Taylor approximation of the absorbance $A(\mu_a,\mu_s')$, which assumes that $A$ depends on $\mu_s$ and $g$ only through $\mu_s'$ (the similarity relation, found to be fairly accurate \cite{Wang_2000}). The first-order Taylor approximation of $A(\mu_a,\mu_s')$ at $\mu_a = \hat{\mu}_a$ and $\mu_s' = \hat{\mu}_s'$ reads
\begin{equation}
      \label{eq:absorbance-taylor-approx}
      A(\mu_a,\mu_s') = A(\hat{\mu}_a, \hat{\mu}_s') + \frac{\partial A}{\partial \mu_a}\Bigr|_{\hat{\mu}_a, \hat{\mu}_s'} (\mu_a - \hat{\mu}_a) + \frac{\partial A}{\partial \mu_s'}\Bigr|_{\hat{\mu}_a, \hat{\mu}_s'} (\mu_s' - \hat{\mu}_s').
\end{equation}
The derivative of $A$ w.r.t. $\mu_a$ has been shown, theoretically and experimentally, to be equal to the mean pathlength $\bar{L}_p$ of photons through the medium \cite{Arridge_1992,Sassaroli_2004}. For consistency, we will also write $\frac{\partial A}{\partial \mu_s} = \bar{L}_s$ and use $\frac{\partial A}{\partial \mu_s'} = \frac{\partial A}{\partial \mu_s}/(1-g)$. The baseline term $A(\hat{\mu}_a, \hat{\mu}_s')$, which we denote $\hat{A}$, is often called the geometry factor $G$ \cite{Madsen_2013a}. Expressing $\mu_a$ and $\mu_s'$ by \cref{eq:total-absorption-coefficient,eq:mie-scattering-coefficient} gives
\begin{equation}
      \label{eq:absorbance-taylor-approximation-wavelength}
      A(\lambda) = \hat{A}(\lambda) + \bar{L}_p(\lambda)\sum_i\tilde{\mu}_{a,i}(\lambda)(c_i - \hat{c}_i) + \bar{L}_s(\lambda)/(1-g)(a(\frac{\lambda}{500})^{-b} - \hat{a}(\frac{\lambda}{500})^{-\hat{b}})
\end{equation}
This expression is nonlinear in the scattering power $b$. Fixing $b$ to its baseline value $\hat{b}$ removes the nonlinearity, and $a$ can be treated as an additional pseudo-chromophore \cite{Kohl_2000}, with concentration $c = a$, and absorption coefficient $\tilde{\mu}_a(\lambda) = \frac{\bar{L}_s(\lambda)}{(1-g)\bar{L}_p(\lambda)}(\frac{\lambda}{500})^{-\hat{b}}$.

\Cref{eq:absorbance-taylor-approximation-wavelength} is the form of the MBLL that we fit to simulated spectra, for which the baseline term $\hat{A}$ is known (\cref{sec:methods-linear}). In measurements, $\hat{A}$ is usually unknown. One then forms the difference $\Delta A(\lambda) = A_2(\lambda) - A_1(\lambda)$ of two spectra that share the same baseline, which gives the differential MBLL (dMBLL). We use it in the variant of our previous work \cite{Ezhov_2024}, which keeps the scattering power $b$ free and weights the scattering term with $\bar{L}_p$:
\begin{equation}
      \label{eq:dmbll}
      \Delta A(\lambda) = \bar{L}_p(\lambda)\left[\sum_i \tilde{\mu}_{a,i}(\lambda)\Delta c_i + \frac{a\left(\frac{\lambda}{500}\right)^{-b} - a_{\text{ref}}\left(\frac{\lambda}{500}\right)^{-b_{\text{ref}}}}{1-g}\right],
\end{equation}
where $a_{\text{ref}}$ and $b_{\text{ref}}$ are the scattering parameters of the reference spectrum $A_1$. The dMBLL explains why in vivo spectra are fitted in differential form (the unknown $G$ cancels; \cref{sec:fitting_absolute_and_differential_spectra}) and why unchanged chromophores drop out of difference spectra (\cref{sec:discussion-homogeneous}). It is used in the in vivo case study (\cref{sec:methods-dmbll-variant}).

\Cref{eq:dmbll} resembles the BLL of \cref{eq:bbl}, with the pathlength $L_p$ replaced by the mean pathlength $\bar{L}_p$. In transmission and fiber-based near-infrared spectroscopy, $\bar{L}_p$ is commonly obtained as the source-detector separation times a tabulated differential pathlength factor (DPF) \cite{chiarelliDifferentialPathlengthFactor2019,Scholkmann_2013}, from time-of-flight measurements \cite{Delpy_1988}, or by fitting the second derivative of the spectrum to the water absorption peak \cite{Matcher_1994,Kaynezhad_2019}. None of these is directly applicable to camera-based reflectance imaging of the exposed cortex: the DPF presupposes a source-detector separation, time-resolved data of sufficient accuracy are difficult to obtain \cite{Giannoni_2018} and absent from public datasets such as \cite{fabeloInVivoHyperspectralHuman2019}, and the water method requires an accurate water estimate and neglects other absorbers at the water peak. Studies that set $\bar{L}_p$ to one for this reason usually also neglect the scattering term of \cref{eq:dmbll}. Here, we instead estimate $\bar{L}_p$ and $\bar{L}_s$ with Monte Carlo simulations and the $\delta$-P1 approximation (\cref{sec:methods-linear}).

\subsection{Semi-Empirical Models}
Semi-empirical models postulate a simple form for the reflectance and fit its remaining parameters to measurements or simulations \cite{wilsonModelsLightPropagation2011,Sokoletsky_2013,Zonios_2011}. We use the model of Jacques, which performed well in a recent comparison \cite{Bahl_2023}. It assumes a Beer-Lambert form $R = \exp(-\mu_aL)$ and a reflectance that depends only on the ratio $N=\mu_s'/\mu_a$:
\begin{equation}
      \label{eq:jacques-model}
      R = \exp(-A_J\delta_{\text{eff}}\mu_a) = \exp(-\frac{A_J}{\sqrt{3(1+N)}}),
\end{equation}
where $\delta_{\text{eff}} = (3\mu_a(\mu_a + \mu_s'))^{-1/2}$ is the penetration depth. Here, $A_J$ is a function of $N$ (for a given refractive index $n$) \cite{Jacques_1999},
\begin{equation}
      \label{eq:jacques-aj}
      A_J(N) = m_1 + m_2\exp(\frac{\log(N)}{m_3})
\end{equation}
with parameters $m_i$ that Jacques reported for $n=1.33$ (\cref{tab:mparams}) and that we refit to MC simulations (\cref{sec:methods-nonlinear}).

\subsection{Explicit and Implicit Pathlengths}
\label{sec:implicit-pathlength}
The MBLL and the nonlinear models differ less in whether they contain a pathlength than in how they treat it. Because $\partial A/\partial \mu_a = \bar{L}_p$ holds for any reflectance model, the absorbance at fixed scattering can be written as
\begin{equation}
      \label{eq:pathlength-integral}
      A(\mu_a, \mu_s') = A(0, \mu_s') + \int_0^{\mu_a} \bar{L}_p(\mu_a'', \mu_s')\, d\mu_a''.
\end{equation}
A nonlinear model such as \cref{eq:delta-p1-reflectance} or \cref{eq:jacques-model} thus contains the full function $\bar{L}_p(\mu_a, \mu_s')$, which adapts to the tissue state during the fit. The MBLL of \cref{eq:absorbance-taylor-approx} replaces this function by its value at the baseline $(\hat{\mu}_a, \hat{\mu}_s')$, which is accurate only near that baseline.

These relations define the axis along which we order the model variants (\cref{tab:model-overview}).

\section{Methods}
\label{sec:solution_approach}
This section describes the linear (\cref{sec:methods-linear}) and nonlinear models (\cref{sec:methods-nonlinear}) and how they are fitted, the datasets and metrics (\cref{sec:datasets_and_metrics}), and the in vivo case study (\cref{sec:methods-dmbll-variant}). \Cref{tab:model-overview} summarizes all model variants and the analyses in which each is used. The MBLL is evaluated by an unconstrained pseudo-inverse and the nonlinear models by bounded nonlinear least squares (NLLS). The dMBLL variants of the in vivo case study are an exception: they are solved with NLLS (\cref{sec:methods-dmbll-variant}). All models are implemented in SpectraFit \cite{SpectraFit_repo}, which also provides a standalone graphical user interface.

Our starting point is the measured absorbance spectra $\boldsymbol{A}_m \in \mathbb{R}^{N_\lambda\times N_s}$, where each value $[\boldsymbol{A}_m]_{ij}$ is the absorbance at a specific wavelength $\lambda_i \in \{\lambda_1 \dots \lambda_{N_\lambda}\}$ for pixel\footnote{We treat the image of size $H \times W$ as a flattened array of $N_s = HW$ pixels, hence the pixel index is one-dimensional.} $j \in [N_s]$. The objective is to obtain chromophore concentrations $\vec{c}_j$ and scattering parameters $a_j, b_j$ for every pixel $j$ by minimizing the difference between model-predicted absorbance $\vec{A}(\vec{c}_j, a_j, b_j)$ and $\vec{A}^{\;m}_j$. This is done in a regular least-squares approach as
\begin{equation}
      \label{eq:lls-problem}
      \vec{p}_j = [\vec{c}_{j}, a_j, b_j]^T
      = \argmin_{\vec{p}} ||\vec{A}^{\;m}_{j} - \vec{A}(\vec{p})||^2,
\end{equation}
where $\vec{A}^{\;m}_{j} = [\boldsymbol{A}_m]_{:j}$ denotes the entire measured absorbance spectrum, including all wavelengths, of pixel $j$. We make the assumption that the parameters $\vec{p}_j$ of each pixel are independent. As a result, we solve $N_s$ independent least-squares problems per image. For models given as expressions of reflectance $R(\mu_a, \mu_s')$ (e.g., \cref{eq:jacques-model,eq:delta-p1-reflectance}), these are related to absorbance spectra $\vec{A}$ via $[\vec{A}]_i = -\log(R(\mu_a(\lambda_i), \mu_s'(\lambda_i)))$ with $\mu_a(\lambda)$ and $\mu_s'(\lambda)$ defined by \cref{eq:total-absorption-coefficient} and \cref{eq:mie-scattering-coefficient} respectively.

\subsection{Linear Models (MBLL)}
\label{sec:methods-linear}
For the MBLL, we estimated the mean pathlengths $\bar{L}_p(\lambda)$ and $\bar{L}_s(\lambda)$ using Monte Carlo simulations and the $\delta$-P1 approximation. These estimates were made for gray matter, tumor tissue and generic blood vessels, using the literature values in \cref{tab:tissue-literature-values}, which are discussed in \cref{sec:datasets_and_metrics}. For blood vessels, we averaged the artery and vein parameters of \cref{tab:tissue-literature-values}, since our in vivo dataset does not distinguish between them either.
\begin{table}[ht]
      \centering
      \caption{Tissue parameters taken from \cite{Caredda_2024b,Jacques_2013,Madsen_2013a}. Hemoglobin and CCO concentrations are given in \textmu M and enter \cref{eq:total-absorption-coefficient-explicit} in mM. $\sigma$ is the standard deviation used to simulate spectra.}
      \label{tab:tissue-literature-values}
      \begin{filecontents*}{simulated/baseline_table.txt}
Parameter	Gray matter	Artery	Vein	Tumor	S
{$c_\text{Hb02}$} [$\mu$M]	64.60000000000001	2279.0	1394.4	32.300000000000004	15.0
{$c_\text{Hbb}$} [$\mu$M]	11.4	46.5	929.6	5.7	15.0
{$c_\text{oxCCO}$} [$\mu$M]	6.4	0.0	0.0	3.2	0.5
{$c_\text{redCCO}$} [$\mu$M]	1.6	0.0	0.0	0.8	0.5
{$f_\text{H20}$} [\%]	73.0	55.00000000000001	55.00000000000001	36.5	1.5
{$f_\text{Fat}$} [\%]	10.0	1.0	1.0	5.0	1.5
a [cm$^{-1}$]	40.8	22.0	22.0	33.6	5
b	3.089	0.66	0.66	1.712	0.015
g	0.85	0.935	0.935	0.96	0
n	1.36	1.4	1.4	1.4	0
\end{filecontents*}
\pgfplotstabletypeset[
            /pgf/number format/fixed zerofill=false,
            columns/Parameter/.style={string type},
            assign column name/.style={
            /pgfplots/table/column name={\ifx#1S
            $\sigma$
            \else
            #1
            \fi}
            }
      ]{simulated/baseline_table.txt}
\end{table}

We instructed MCX to simulate an infinitely wide tissue. As the tissue depth $z$, we used $z=12$\,cm and specified full absorption of photons beyond this depth. As shown in \cref{fig:pl-comparison}, the mean pathlength did not exceed 2\,cm, so this depth suffices to represent a semi-infinite medium. Simulations were performed using $N_p=10^7$ photon packets. The mean pathlength $\bar{L}_p$ is computed as $\frac{\partial A}{\partial \mu_a}$ with $A = -\log R(\mu_a, \mu_s)$ and $R$ defined by \cref{eq:mcs-reflectance}. This leads to
\begin{equation}
      \label{eq:mc-pathlength}
      \bar{L}_p = \frac{\sum_i^{N_p} w_i L_{p, i}}{\sum_i^{N_p} w_i}.
\end{equation}
The derivation of $\bar{L}_s$ is more involved (\cref{sec:derivation_of_scatterlength_from_mc}) and yields
\begin{equation}
      \label{eq:mc-scatterlength}
      \bar{L}_s = \frac{\sum_i^{N_p} w_i(L_{p, i} - s_i/\mu_s)}{\sum_i^{N_p} w_i} = \bar{L}_p - \frac{\bar{s}}{\mu_s},
\end{equation}
where $s_i$ is the number of scatter events for packet $i$, and $\bar{s}$ its weighted average.

Analogously, the pathlength $\bar{L}_p$ and $\bar{L}_s$ from the $\delta$-P1 approximation can be obtained by computing the derivative of $-\log R$ w.r.t. $\mu_a$ and $\mu_s$ with $R$ defined in \cref{eq:delta-p1-reflectance}. The resulting expressions are lengthy and are not listed here; we computed them with the symbolic algebra system sympy \cite{meurerSymPySymbolicComputing2017}.

For comparison, \cref{fig:pl-comparison} also shows the corresponding derivatives of Jacques' model. Apart from the pixelwise pathlengths of \cref{sec:methods-dmbll-variant}, we did not combine the MBLL with Jacques' model: its $m$-parameters are themselves fitted to MC simulations, so its derivatives cannot be more accurate than the MC pathlengths, whereas the $\delta$-P1 approximation yields pathlengths without any MC simulation. We compare the MBLL with MC and $\delta$-P1 pathlengths against the common choice of constant values $\bar{L}_p = 1$ and $\bar{L}_s = 0$, and against the MC gray matter pathlengths applied to every spectrum regardless of its tissue type.

The MBLL of \cref{eq:absorbance-taylor-approximation-wavelength} is fitted to the absolute simulated spectra (\cref{sec:fitting_absolute_and_differential_spectra}) by a pseudo-inverse. Its chromophore and scattering terms form the matrix
\begin{equation}
      M =
      \begin{pmatrix}
            \bar{L}_p(\lambda_1) \tilde{\mu}_{a,1}(\lambda_1) & \cdots & \bar{L}_p(\lambda_1) \tilde{\mu}_{a,N_c}(\lambda_1) & \bar{L}_s(\lambda_1)/(1-g)(\frac{\lambda_1}{500})^{-\hat{b}} \\
            \vdots &  & \vdots & \vdots \\
            \bar{L}_p(\lambda_{N_\lambda}) \tilde{\mu}_{a,1}(\lambda_{N_\lambda}) & \cdots & \bar{L}_p(\lambda_{N_\lambda}) \tilde{\mu}_{a,N_c}(\lambda_{N_\lambda}) & \bar{L}_s(\lambda_{N_\lambda})/(1-g)(\frac{\lambda_{N_\lambda}}{500})^{-\hat{b}}
      \end{pmatrix}
      \in \mathbb{R}^{{N_\lambda} \times (N_c + 1)}.
\end{equation}
Moving the baseline values $\hat{\vec{A}}$ and $\hat{\vec{p}}$ to the left-hand side of \cref{eq:absorbance-taylor-approximation-wavelength} gives the absolute parameters as
\begin{equation}
      \label{eq:mbll-pinv}
      \vec{p} =
      \begin{bmatrix}
            c_1 \\
            \vdots \\
            c_{N_c} \\
            a
      \end{bmatrix}
      = M^{+}(\vec{A}^{\;m} - \hat{\vec{A}} + M\hat{\vec{p}}),
\end{equation}
where $M^{+}$ is the pseudo-inverse of $M$. As discussed in \cref{sec:the_modified_beer-lambert_law}, $\vec{p}$ does not include the scattering power $b$. The baseline term $G(\lambda) = A(\hat{\mu}_a(\lambda), \hat{\mu}_s'(\lambda))$ is known for simulated spectra (computed with the $\delta$-P1 approximation or stored with the MC pathlengths), so the MBLL yields absolute concentrations here, which makes the comparison with the nonlinear models more direct.

\subsection{Nonlinear Models}
\label{sec:methods-nonlinear}
The nonlinear models are fitted by iterative NLLS optimization. They require no pathlength input, since their pathlength is implicit (\cref{sec:implicit-pathlength}). For this study, we used the NLLS procedure implemented in scipy \cite{virtanenSciPy10Fundamental2020}. The $\delta$-P1 approximation can be directly passed to the NLLS function. For Jacques' model, the $m$-parameters must first be determined from Monte Carlo simulations. We first determined one set of parameters for all tissue types (\emph{general}). For this purpose, we built a set of $(\mu_a, \mu_s')$ pairs, by computing the absorption/scattering coefficients of each tissue type using \cref{tab:tissue-literature-values}. For each $(\mu_a, \mu_s')$ pair, one MC simulation was performed using an average refractive index of $n=1.38$ and the MC settings mentioned above. Each simulation produced an estimate of reflectance $R$, with which we can compute $A_J$ using \cref{eq:jacques-model} as $A_J = -\log(R)/(\delta_{\text{eff}}\mu_a)$. This produces a set of pairs $(A_J, N=\mu_s'/\mu_a)$, to which we finally fit the expression of \cref{eq:jacques-aj} to find estimates of the $m$-parameters. \Cref{eq:jacques-aj} fits most of the generated $(A_J, N)$ pairs, but describes low values of $N$, which occur for blood vessel tissue at short wavelengths, poorly. We therefore also determined a separate set of $m$-parameters for each tissue type (\emph{specific}), by repeating these steps with the $(\mu_a, \mu_s')$ pairs of one tissue at a time. The fitted parameters and the resulting $A_J(N)$ functions are shown in \cref{sec:jacques-params}.

Lastly, we combined spectra predicted by Monte Carlo simulations with an NLLS procedure. Similar approaches have been reported before, and are often termed Inverse Monte Carlo \cite{Seo_2007,Hayakawa_2001,Jones_2008,palmerMonteCarlobasedInverse2006a,fredrikssonInverseMonteCarlo2012,Lan_2023}. Running a new MC simulation per wavelength at every NLLS iteration would take years per image. White Monte Carlo (\cref{sec:monte_carlo_simulation_of_light}) avoids new simulations for changes in $\mu_a$, but only at fixed $\mu_s$. We therefore run many WMC simulations with $\mu_a = 0$ and linearly increasing scattering coefficients $\mu_s = \mu_s^k = \mu_s^0 + k \times \delta \mu_s$, and store the corresponding sets of photon pathlengths $\{L_{p, i}^k\}$. When absorbance has to be computed for a certain pair of $(\mu_a, \mu_s)$ we compute the absorbance at adjacent scattering coefficients $\mu_s^k$ and $\mu_s^{k+1}$, such that $\mu_s^k \le \mu_s \le \mu_s^{k+1}$, using the two sets of photon pathlengths  $\{L_{p, i}^k\}$ and  $\{L_{p, i}^{k+1}\}$. The absorbance of interest is now linearly interpolated as
\begin{equation}
      \label{eq:inverse-mc}
      A(\mu_a, \mu_s) = \frac{\mu_s^{k+1} - \mu_s}{\delta \mu_s} A(\mu_a, \mu_s^k) + \frac{\mu_s - \mu_s^k}{\delta \mu_s} A(\mu_a, \mu_s^{k+1}).
\end{equation}
This approach avoids the approximations of Inverse MC methods based on scaling techniques \cite{Seo_2007,Hayakawa_2001,Jones_2008,sassaroliMonteCarloProcedure1998} and requires interpolation only in $\mu_s$, unlike lookup-table approaches that interpolate in both $\mu_s$ and $\mu_a$ \cite{Lan_2023,palmerMonteCarlobasedInverse2006a,Bender_2009}. For our experiments, we performed 30 MC simulations with $\mu_s$ values in the range of 10-500cm$^{-1}$. To reduce memory consumption, we significantly reduced the number of photons to $N_p=10^5$, which did not noticeably change the simulation results, likely because of the simple tissue geometry. The entire simulation data is about 300MB. To speed up the NLLS procedure, we supplied the derivatives $\partial A/\partial \mu_a$ and $\partial A/\partial \mu_s$ analytically, by differentiating \cref{eq:inverse-mc}, instead of computing them numerically.
The NLLS solver accepts bounds such as $0 < f_{\text{fat}} < 1$ and $0 < f_{\text{H}_2\text{O}} < 1$. We found no upper bounds for CCO concentrations in the literature, but similar bounds can be set for hemoglobin. To this end, we optimize for the blood volume fraction $f_{\text{blood}}$ and the oxygen saturation $S$, instead of $c_{\text{HbO}_2}$ and $c_{\text{HHb}}$. These are related via
\begin{equation}
      \begin{aligned}
            c_{\text{HbT}} &= f_{\text{blood}} \times \rho/m, \\
            c_{\text{HbO}_2} &= S \times c_{\text{HbT}}, \\
            c_{\text{HHb}} &= (1-S) \times c_{\text{HbT}},
      \end{aligned}
\end{equation}
where $\rho = 150$ g/L is the hemoglobin concentration of whole blood and $m = 64500$ g/mol is the molecular weight of the hemoglobin tetramer. Both $f_{\text{blood}}$ and $S$ can be bounded to $[0, 1]$. Note that NLLS procedures typically cannot handle constraints spanning multiple variables. Therefore, we did not enforce the constraint $0 < f_{\text{blood}} + f_{\text{fat}} + f_{\text{H}_2\text{O}} \le 1$. In preliminary tests, optimizers that support such constraints were too slow for images with thousands of pixels.

Fitting nonlinear models to differential spectra requires an additional step. We aim to optimize
\begin{equation}
      \min || (\vec{A}^{\;m}_2 - \vec{A}^{\;m}_1) - (\vec{A}(\vec{p}_2) - \vec{A}(\vec{p}_1)) ||^2,
\end{equation}
which removes the offset $G$ (\cref{sec:the_modified_beer-lambert_law}). The difficulty is that $\vec{A}(\vec{p}_2) - \vec{A}(\vec{p}_1)$ does not lead to an expression in which the chromophores enter only through their concentration differences $\Delta \vec{c}$, in contrast to the dMBLL. The parameters $\vec{p}_{\text{ref}}$ of at least one reference pixel therefore have to be known a priori. Including them in the fit of the entire image,
\begin{equation}
      \label{eq:total-differential-nlls}
       \min \sum_j^{N_s} || (\vec{A}^{\;m}_\text{ref} - \vec{A}^{\;m}_j) - (\vec{A}(\vec{p}_\text{ref}) - \vec{A}(\vec{p}_j)) ||^2,
\end{equation}
would couple all residuals and turn $N_s$ independent problems of size $N_c+2$ into one problem with $N_s \times (N_c+2)$ parameters, at a much higher runtime. We therefore treat $\vec{p}_{\text{ref}}$ as a hyperparameter. We sample candidate values around literature means, solve \cref{eq:total-differential-nlls} with $\vec{p}_{\text{ref}}$ held constant, and keep the candidate with the lowest residual. For this search, we used ray-tune \cite{liawTuneResearchPlatform2018} with the ASHA scheduler \cite{liSystemMassivelyParallel2020}, which stops poorly performing candidates early.

\begin{table}[ht]
      \centering
      \caption{Model variants compared in this study, grouped along the axis of \cref{sec:implicit-pathlength} from a constant to a self-consistent pathlength, and the analyses in which each is used. ``Simulated'' refers to the simulated dataset (\cref{sec:results-simulated}). For HELICoiD, ``maps'' refers to the dMBLL case study on image 015-01 (\cref{sec:helicoid-dmbll-maps}) and ``averages'' to the tissue-averaged concentrations of the nonlinear models on three other images (\cref{sec:results-helicoid}).}
      \label{tab:model-overview}
      \footnotesize
      \setlength{\tabcolsep}{4pt}
      \begin{tabular}{p{2.9cm}p{1.9cm}p{3.2cm}p{2.6cm}p{1.4cm}p{2.0cm}}
            \toprule
            Model & Equation & Pathlength & Fit & Simulated & HELICoiD \\
            \midrule
            \multicolumn{6}{l}{\emph{Constant pathlength}} \\
            MBLL, $\bar{L}_p = 1$ & \cref{eq:absorbance-taylor-approximation-wavelength} & $\bar{L}_p = 1$, $\bar{L}_s = 0$ & pseudo-inverse, unbounded & \checkmark & --- \\
            dMBLL variant (i) & \cref{eq:dmbll} & $\bar{L}_p = 1$ & NLLS, only $a, b$ bounded & --- & maps \\
            \midrule
            \multicolumn{6}{l}{\emph{Fixed pathlength of one tissue type, applied to all spectra}} \\
            MBLL, gray matter $\bar{L}_p$ & \cref{eq:absorbance-taylor-approximation-wavelength} & MC gray matter, all tissues & pseudo-inverse, unbounded & \checkmark & --- \\
            dMBLL variant (ii) & \cref{eq:dmbll} & MC gray matter, all pixels & NLLS, only $a, b$ bounded & --- & maps \\
            \midrule
            \multicolumn{6}{l}{\emph{Fixed tissue-specific pathlengths (tissue labels required)}} \\
            MBLL+MC & \cref{eq:absorbance-taylor-approximation-wavelength} & MC, tissue-specific & pseudo-inverse, unbounded & \checkmark & --- \\
            MBLL+$\delta$-P1 & \cref{eq:absorbance-taylor-approximation-wavelength} & $\delta$-P1, tissue-specific & pseudo-inverse, unbounded & \checkmark & --- \\
            \midrule
            \multicolumn{6}{l}{\emph{Pixelwise pathlengths, estimated once}} \\
            dMBLL variant (iii) & \cref{eq:dmbll} & pixelwise, Jacques & NLLS, only $a, b$ bounded & --- & maps \\
            dMBLL variant (iv) & \cref{eq:dmbll} & pixelwise, $\delta$-P1 & NLLS, only $a, b$ bounded & --- & maps \\
            \midrule
            \multicolumn{6}{l}{\emph{Self-consistent pathlength (nonlinear models)}} \\
            Jacques, specific & \cref{eq:jacques-model,eq:jacques-aj} & implicit & NLLS, bounded & \checkmark & averages \\
            Jacques, general & \cref{eq:jacques-model,eq:jacques-aj} & implicit & NLLS, bounded & \checkmark & averages \\
            $\delta$-P1 & \cref{eq:delta-p1-reflectance} & implicit & NLLS, bounded & \checkmark & averages \\
            Inverse MC & \cref{eq:inverse-mc} & implicit & NLLS, bounded & \checkmark{} & averages  \\
            \bottomrule
      \end{tabular}
\end{table}

\subsection{Datasets and Metrics}
\label{sec:datasets_and_metrics}
We used two datasets. For a quantitative evaluation, we simulated absorbance spectra with known concentrations and scattering parameters using MC, 10 per tissue type, based on the literature values of \cref{tab:tissue-literature-values} \cite{Caredda_2024b,Jacques_2013,Madsen_2013a}. We found no published chromophore concentrations for brain tumor tissue, and could not derive feasible concentrations with our chromophore set from published tumor absorption spectra such as \cite{shapeyOpticalPropertiesHuman2022}.\footnote{These spectra were also measured on excised tissue. In vivo spectra could differ due to blood drainage \cite{Madsen_2013a}.} This suggests that further chromophores contribute to tumor absorption. Since the absorption of brain tumor has been reported to be comparable to that of white matter \cite{Madsen_2013a}, and white matter concentrations have been approximated as half of the gray matter concentrations \cite{kaoQuantifyingTissueOptical2022}, we used half of the gray matter concentrations together with the tumor scattering parameters of \cref{tab:tissue-literature-values}. We refer to the result as \emph{tumor} tissue, also in figures and tables. Because the halving also applies to water and fat, its water fraction of 36.5\,\% is lower than expected for tumor tissue, which tends to be more hydrated than healthy brain tissue. The class therefore does not represent tumor composition; it serves only as a low-absorption tissue with absorbance in the range expected for tumor, which suffices to compute pathlengths and to test concentration reconstruction at such absorbance levels.

For simulating spectra, the parameters (concentrations and scattering) were sampled from a Gaussian distribution, using the literature values in \cref{tab:tissue-literature-values} as mean and the standard deviations listed in the last column of \cref{tab:tissue-literature-values}. One additional spectrum was computed from parameters perturbed by the whole standard deviation, i.e., $p = \bar{p} + \sigma$, while another spectrum was computed from unperturbed parameters, i.e., $p = \bar{p}$. For the unperturbed parameters, blood vessel spectra reach absorbances of about 6 below 590\,nm, roughly three times those of gray matter, while tumor spectra lie slightly below gray matter throughout. Each spectrum has a wavelength range of 520 to 910nm, with steps of 15nm.
With this dataset, we evaluated all models in their forward, i.e., prediction of absorbance spectra, and backward capabilities, i.e., reconstruction of concentrations from absorbance spectra. Both tests are evaluated with the average normalized root mean squared error. For the forward evaluation, this metric is given for each tissue type $t$ as
\begin{equation}
      \text{ANRMSE}^F_{t} = \frac{1}{N_t} \sum_j^{N_t} \frac{\sqrt{\frac{1}{N_\lambda}||\vec{A}^{\;m}_{t_j} - \vec{A}(\vec{p}^{\;\text{GT}}_{t_j})||^2}}{\frac{1}{N_\lambda}\sum_{i} [\boldsymbol{A}_m]_{i{t_j}}},
\end{equation}
where $t_j$, $j \in \{1, \dots, N_t\}$, denotes the index of the $j$-th spectrum of type $t$, and $\vec{p}^{\;\text{GT}}_{t_j}$ the ground truth parameters of spectrum $t_j$. Similarly, the ANRMSE for the backward calculation is computed as
\begin{equation}
      \label{eq:anrmseb}
      \text{ANRMSE}^B_{t} = \frac{1}{N_t} \sum_j^{N_t} \frac{\sqrt{\frac{1}{N_c}||\vec{c}^{\;\text{GT}}_{t_j} - \vec{c}_{t_j}||^2}}{\frac{1}{N_c} \sum_{i} [\vec{c}^{\;\text{GT}}_{t_j}]_i},
\end{equation}
where $\vec{c}_{t_j}$ are the predicted concentrations for spectrum $t_j$. Note that we compute the $\text{ANRMSE}^B$ using only concentrations, not scattering parameters. We do so because the MBLL cannot recover the scattering power $b$. Moreover, the scattering parameters are not the quantities of interest in chromophore mapping. For both the forward and backward evaluation, we will report the ANRMSE for every tissue type and average it over all tissue types.

Because $\vec{c}$ combines molar concentrations with volume fractions, the $\text{ANRMSE}^B$ depends on the chosen units. With the units of \cref{eq:total-absorption-coefficient-explicit} (mM and fractions), the normalizing mean is dominated by the water fraction, and the metric measures absolute rather than relative errors. An error of 15\,\textmu M in $c_{\text{HHb}}$, which exceeds its literature value, weighs as much as an error of 1.5 percentage points in $f_{\text{H}_2\text{O}}$. Relative errors in low-concentration chromophores such as HHb and CCO therefore contribute little to the $\text{ANRMSE}^B$. The reconstructed concentrations of every chromophore, relative to the ground truth, are shown in \cref{fig:simulated-backward}.

\begin{figure}[htp]
      \centering
      \includegraphics[width=0.6\textwidth]{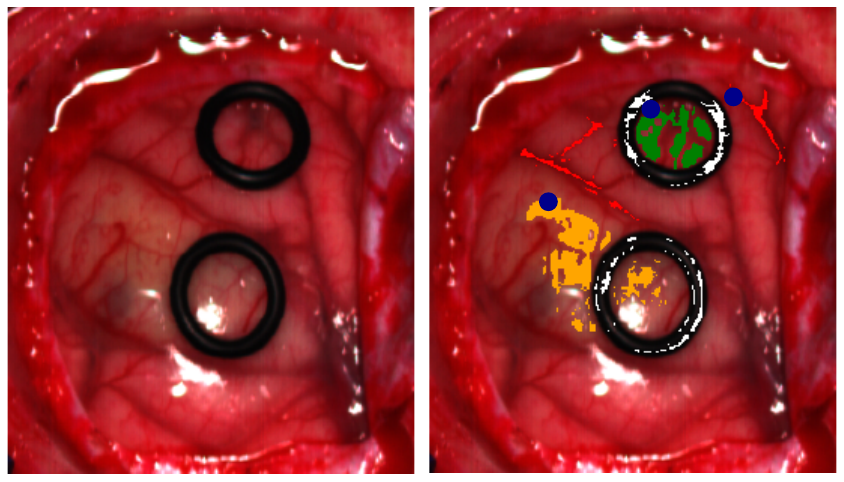}
      \caption{Image ``020-01'' of the HELICoiD dataset. Unaltered on the left, with overlaid labels on the right. Green indicates gray matter, red indicates blood vessels, and orange indicates tumor tissue. Blue dots mark reference pixels.}
      \label{fig:helicoid-example0}
\end{figure}

The in vivo dataset is the Human Brain Image Database of the HELICoiD project \cite{fabeloInVivoHyperspectralHuman2019}. This dataset consists of 36 in vivo brain images, captured during surgery at the University Hospital Southampton in the UK, and the University Hospital of Gran Canaria Doctor Negrín in Spain. Images were made of the exposed cortex, i.e., after removal of part of the skull. The HSI system captured 826 spectral bands in a range of 400 to 1000nm. The main objective of HELICoiD was the delineation of brain tumors. Therefore, some pixels were labeled according to their tissue type as normal gray matter, blood vessel, tumor or background. Reflectance is obtained from the raw camera intensities by subtracting the dark count and dividing by the image of a white reference panel; the panel reflectance $R_{\text{white}}$, usually close to 100\,\%, is often omitted from this normalization \cite{liReviewSpectralImaging2013}. An example image of the HELICoiD dataset is shown in \cref{fig:helicoid-example0}.
For our study, we clipped the absorbance spectra of HELICoiD to be in 520-900nm, since we could only find chromophore absorption coefficients for this range in the literature. Because of its runtime, the Inverse MC model was fitted to only every 18th wavelength in this range (30 wavelengths).
The HELICoiD dataset does not contain ground truth concentrations, therefore our evaluation will be limited to a qualitative assessment.

\subsubsection{Absolute and Differential Spectra}
\label{sec:fitting_absolute_and_differential_spectra}
Simulated spectra contain no offsets from background light or imprecise reflectance normalization, so we fit them as absolute spectra. HELICoiD spectra are fitted as differential spectra, following common practice; besides $G(\lambda)$, this also removes offsets from reflectance normalization, such as the constant offset $\log(R_\text{white})$ that results from omitting the panel reflectance.
\subsection{In Vivo Case Study: dMBLL Under Different Pathlength Assumptions}
\label{sec:methods-dmbll-variant}
The simulated benchmark lacks the pixelwise step of the axis (\cref{sec:implicit-pathlength}), because tissue-specific pathlengths can be assigned there from known tissue types. In vivo, tissue labels are sparse, and pixelwise pathlengths are the practical alternative. This subsection describes an illustrative study of the intermediate steps of the axis in vivo, using the dMBLL-based unmixing of our previous work \cite{Ezhov_2024}, as implemented in SpectraFit \cite{SpectraFit_repo}. We apply it to HELICoiD image 015-01 and reconstruct the same differential spectra four times, changing only the pathlength input: (i) a unit pathlength, $\bar{L}_p = 1$; (ii) the MC gray matter pathlength applied to every pixel; and pixelwise pathlengths derived from (iii) Jacques' model and (iv) the $\delta$-P1 approximation.

The workflow of \cite{Ezhov_2024} fits the dMBLL of \cref{eq:dmbll}. Because of its nonlinearity in $b$, it is solved with bounded NLLS instead of a pseudo-inverse; the concentration changes $\Delta c_i$ are left unbounded, while $a$ and $b$ are bounded. The scattering parameters $(a_{\text{ref}}, b_{\text{ref}})$ of the reference spectrum are determined beforehand by a grid search that minimizes the mean residual over the image.

The pixelwise pathlengths are obtained in two steps. First, the dMBLL is solved with $\bar{L}_p=1$. The resulting concentration changes are added to the gray matter baseline of \cref{tab:tissue-literature-values} and, together with the fitted $(a, b)$, give $\mu_a(\lambda)$ and $\mu_s'(\lambda)$ for every pixel. Second, $\bar{L}_p(\lambda) = \partial A/\partial \mu_a$ is evaluated pixelwise from the $\delta$-P1 approximation or from Jacques' model at these coefficients. For both models we use the gray matter anisotropy and refractive index ($g=0.85$, $n=1.36$) for every pixel. Jacques' model uses the general $m$-parameters (\cref{sec:jacques-params}).

The case study measures how strongly the maps depend on the pathlength assumption. Lacking ground truth, we judge the resulting maps by two criteria: whether a feature persists across pathlength assumptions, and whether it is physiologically plausible.

\section{Results}
\label{sec:results}
\subsection{Pathlengths}
\label{sec:results-pathlengths}
\begin{figure}[htp]
      \centering
      \includegraphics[width=0.75\textwidth]{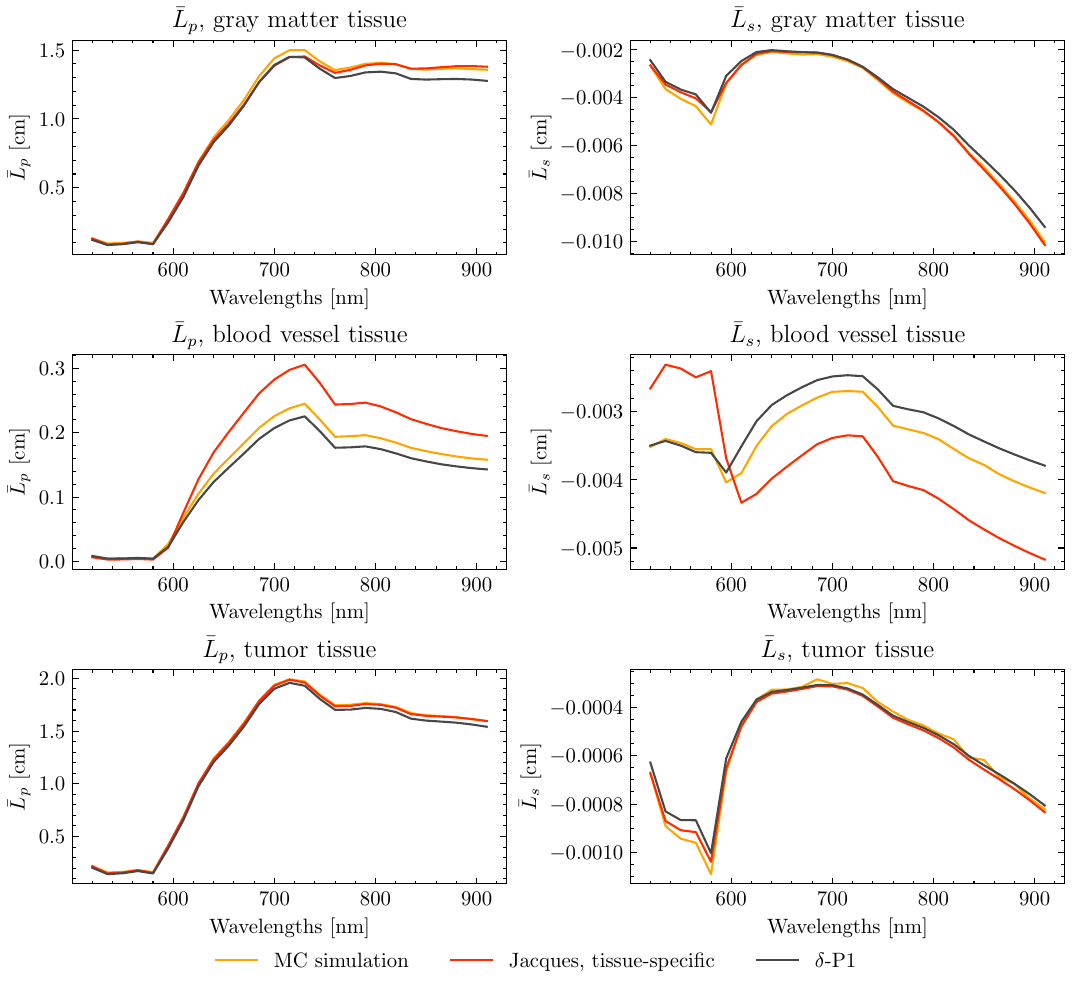}
      \caption{$\bar{L}_p$ and $\bar{L}_s$ for different tissue types, obtained by different methods.}
      \label{fig:pl-comparison}
\end{figure}
\Cref{fig:pl-comparison} shows $\bar{L}_p$ and $\bar{L}_s$ for the three tissue classes. For gray matter and tumor tissue, the estimates from MC simulations, the $\delta$-P1 approximation and Jacques' model are nearly indistinguishable. For blood vessels they diverge, because the high absorption of blood violates the diffusion assumption $\mu_s' \gg \mu_a$. The pathlengths depend strongly on wavelength. For gray matter, $\bar{L}_p$ is only about 0.1\,cm in the 520-600\,nm range, where hemoglobin absorption dominates, and exceeds 1\,cm in the near infrared. A unit pathlength therefore overestimates $\bar{L}_p$ by about an order of magnitude at short wavelengths. $\bar{L}_s$ is negative for all tissues, because stronger scattering increases the remitted light and thus lowers the absorbance, and it is much smaller in magnitude than $\bar{L}_p$.

\subsection{Simulated Dataset}
\label{sec:results-simulated}
We tested the models in both a forward and a backward fashion. \Cref{fig:simulated-forward} in \cref{ap:additional_results} shows the predicted spectra for the set of ground truth parameters with the strongest perturbation.
All models perform well as forward models, and their predictions are hardly distinguishable. The MBLL predictions for blood vessel tissue (left column, center rows of \cref{fig:simulated-forward}) are slightly inaccurate in the 600-800\,nm range, possibly because of the averaged artery/vein pathlength (\cref{sec:methods-linear}). The nonlinear models (right column) show no such error. Jacques' model with general parameters is inaccurate at short wavelengths for blood vessel tissue, which reflects the poor fit of its $A_J(N)$ function at low $N$ (\cref{fig:jacques-params}).

With constant pathlengths, the MBLL predictions deteriorate (\cref{fig:simulated-forward-constant-pl} in \cref{ap:additional_results}). Setting $\bar{L}_p = 1$ and omitting $\bar{L}_s$ does not produce plausible spectra, most visibly for vein tissue. The gray matter pathlength works well for gray matter and reasonably for tumor tissue, although it roughly doubles the forward error for the latter compared with tumor pathlengths (0.213 vs.\ 0.101, \cref{tab:simulated-forward-error}). For blood vessels, whose optical properties differ much more from gray matter, it predicts implausibly high absorbances, and for artery tissue it performs even worse than $\bar{L}_p = 1$.

\Cref{tab:simulated-forward-error} lists the forward error (ANRMSE$^F$, \cref{sec:datasets_and_metrics}) over all simulated spectra and confirms these observations.
\begin{table}[ht]
      \centering
      \caption{ANRMSE$^F$ on simulated dataset.}
      \begin{filecontents*}{simulated/forward/squared_attenuation_error_table.txt}
Models	Gray matter	Artery	Vein	Tumor	Average
MBLL+MC	0.025838254141254038	0.11871479958517242	0.08553076520735076	0.10072035688441648	0.08270104395454843
MBLL+$\delta$-P1	0.048383983774318046	0.11225869085834848	0.1312814651240152	0.10557881091389042	0.09937573766764304
MBLL, $\bar{L}_p=1$	1.2466825304695226	0.3506067008171069	3.5713883814545166	1.1772603586053998	1.5864844928366364
MBLL, gray matter $\bar{L}_p$	0.025838254141254038	3.036166607474785	2.9027864757611654	0.21322327101002997	1.5445036520968085
Jacques, specific	0.02835652152907302	0.04583154720144736	0.04275224388160752	0.04489429206106266	0.04045865116829764
Jacques, general	0.1004839725558877	0.26308844677873816	0.25157814554835656	0.0606813623873784	0.16895798181759022
{$\delta$}-P1	0.053174909961019326	0.06861183500055651	0.06631705609340652	0.045386520041478084	0.05837258027411511
Inverse MC	0.022803768379208098	0.01565700810369249	0.01405516830905822	0.024329527524473128	0.019211368079107984
\end{filecontents*}
\pgfplotstabletypeset[
            columns/Models/.style={string type},
      ]{simulated/forward/squared_attenuation_error_table.txt}
      \label{tab:simulated-forward-error}
\end{table}
The MBLL with tissue-specific pathlengths performs well, but, apart from gray matter, not as well as the nonlinear models. Without tissue-specific pathlengths, its predictions are poor. A unit pathlength raises the average error from 0.083 to 1.586, and for gray matter by a factor of about 50 (1.247 vs.\ 0.026). Jacques' model with tissue-specific parameters clearly outperforms its general variant and the $\delta$-P1 approximation. The Inverse MC model is the most accurate, but in forward mode it only performs the interpolation of \cref{eq:inverse-mc} on MC data, so its high accuracy on an MC-generated dataset is expected.

\begin{table}[ht]
      \centering
      \caption{ANRMSE$^B$ on simulated dataset.}
      \begin{filecontents*}{simulated/backward/squared_concentration_error_table.txt}
Models	Gray matter	Artery	Vein	Tumor	Average
MBLL+MC	0.0032963793839306376	0.16019654452630788	0.28571585553941664	0.0040321881706254096	0.11331024190507014
MBLL+$\delta$-P1	0.014353574849084528	0.26715603427554435	0.38498499130920366	0.010354307655066723	0.16921222702222483
MBLL, $\bar{L}_p=1$	0.05262645683658924	0.25934848768219476	0.2585974123029039	0.04867944398204003	0.15481295020093197
MBLL, gray matter $\bar{L}_p$	0.0032963793839306376	0.07060660647689239	0.2479323538656484	0.011235956501744136	0.0832678240570539
Jacques, specific	0.009618870217557128	0.027884784145446304	0.07730083311609251	0.007163432265301347	0.030491979936099322
Jacques, general	0.005329337463329494	0.027048591972352046	0.02104995803429754	0.005750394694955696	0.014794570541233693
{$\delta$}-P1	0.006658910544058558	0.06955393337590327	0.07606804011120456	0.00606279970808315	0.039585920934812384
Inverse MC	0.0023002335672657266	0.025550682326982325	0.03037091356099032	0.0038023763043087324	0.015506051439886776
\end{filecontents*}
\pgfplotstabletypeset[
            precision=4,
            columns/Models/.style={string type},
      ]{simulated/backward/squared_concentration_error_table.txt}
      \label{tab:simulated-backward}
\end{table}

\Cref{tab:simulated-backward} shows the backward error (ANRMSE$^B$) over the simulated dataset (concentrations per chromophore are shown in \cref{fig:simulated-backward} in \cref{ap:additional_results}).
Because the test spectra lie close to the literature means, an estimate that simply returns these means (the prior-mean baseline) would already reach roughly 0.08 for gray matter, 0.15 for tumor tissue and 0.025 for blood vessels, as estimated from the standard deviations of \cref{tab:tissue-literature-values}.
For gray matter and tumor tissue, the pathlength matters most. With tissue-specific MC pathlengths, the MBLL (0.0033 and 0.0040) is beaten only by Inverse MC, whereas a unit pathlength (0.053 for gray matter) improves only modestly on the prior-mean baseline. For blood vessels, every model fails. The linear models are 3 to 15 times worse than the baseline, and even the best nonlinear models, Jacques' model with general parameters and Inverse MC, only come close to it. These two are also the most accurate models on average (0.0148 and 0.0155). Because the vessel spectra dominate the all-tissue averages, the gray matter pathlength and even $\bar{L}_p = 1$ look competitive there. Over gray matter and tumor alone, the error is 0.004 for MBLL+MC, 0.007 with the gray matter pathlength and 0.051 with a unit
pathlength.

\subsection{In Vivo (HELICoiD) Dataset}
\label{sec:results-invivo}

\subsubsection{Nonlinear Models}
\label{sec:results-helicoid}
All nonlinear models were fitted to differential spectra of three HELICoiD images (\cref{sec:fitting_absolute_and_differential_spectra}), formed relative to a gray matter reference pixel. The tissue-averaged concentrations are shown in \cref{fig:helicoid-barplot_new} in \cref{ap:additional_results}.

All models report similar concentrations for gray matter, mostly in plausible ranges, except for oxCCO and fat, which are too high (the fat volume fraction reaches about 60\,\%). Tumor concentrations are difficult to judge without reliable literature values, but the high hemoglobin values could reflect the strong vascularization of tumors \cite{wesselingAngiogenesisBrainTumors1997}. For blood vessels, all models report excessive fat and too little hemoglobin (\cref{sec:discussion-homogeneous}). Computing the concentrations of one image took on average 0.4\,s with the MBLL, 87\,s with Jacques' model, 240\,s with the $\delta$-P1 model, and about 6\,h with the Inverse MC model.\footnote{These times were obtained on an AMD EPYC 7452 CPU, which performed NLLS optimization concurrently in 30 threads.}

\subsubsection{dMBLL Maps Under Different Pathlength Assumptions}
\label{sec:helicoid-dmbll-maps}
\begin{figure}[htp]
    \centering

    \begin{subfigure}{\textwidth}
        \centering
        \makebox[\textwidth][c]{%
            \includegraphics[width=\textwidth]{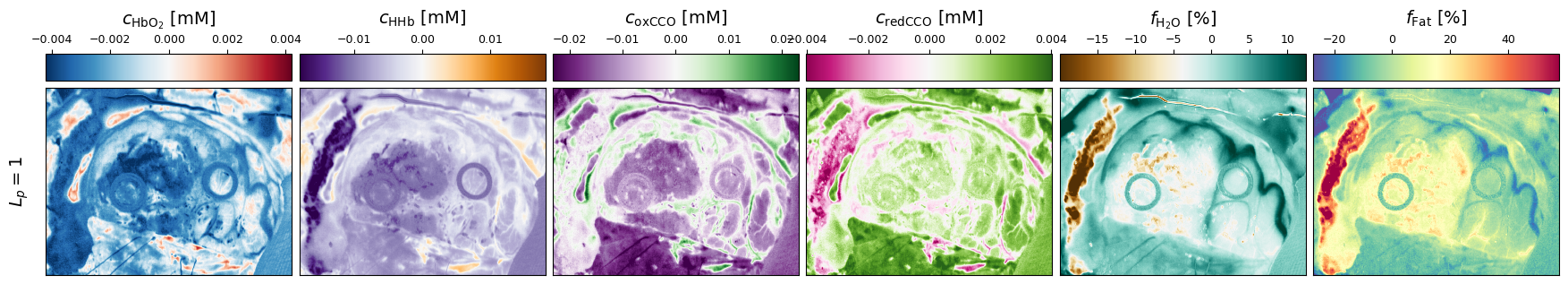}}
        \caption{Chromophore concentrations computed using a unit pathlength assumption.}
        \label{fig:concentration-images01-a}
    \end{subfigure}

    \vspace{0.5em}

    \begin{subfigure}{\textwidth}
        \centering
        \makebox[\textwidth][c]{%
            \includegraphics[width=\textwidth]{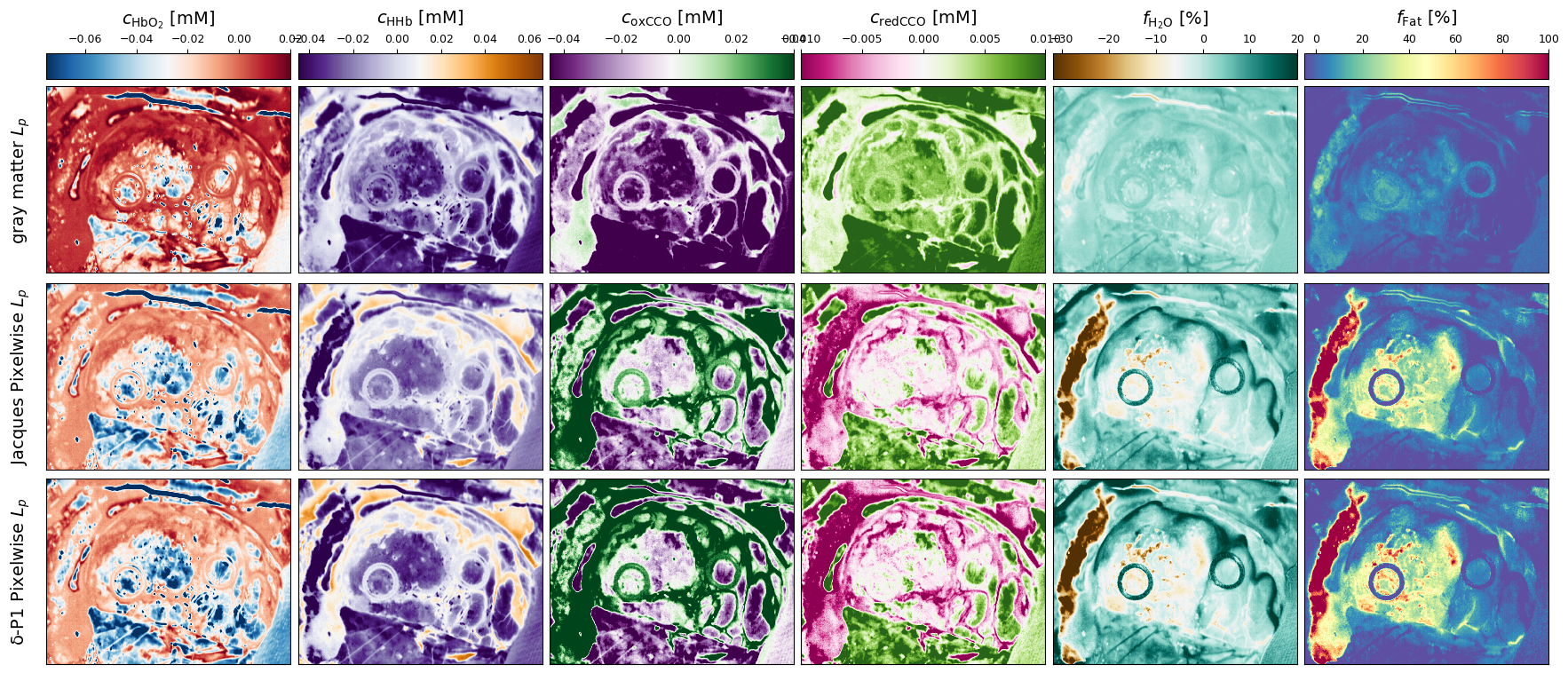}}
        \caption{Chromophore concentrations computed using wavelength-dependent pathlength assumptions.}
        \label{fig:concentration-images01-b}
    \end{subfigure}

    \caption{Chromophore concentration changes computed with the dMBLL variant of \cref{eq:dmbll} under different pathlength assumptions for hyperspectral image ``015-01'' of the HELICoiD dataset.}
    \label{fig:concentration-images01}
\end{figure}

\Cref{fig:concentration-images01} shows the maps of image 015-01 for the four pathlength assumptions of \cref{sec:methods-dmbll-variant}: variant (i) in \cref{fig:concentration-images01-a} and variants (ii)-(iv) in \cref{fig:concentration-images01-b}. On identical spectra, the pathlength input changes both the magnitude of the reconstructed changes and the tissue contrast in the maps.

With $\bar{L}_p=1$, hemoglobin changes stay within a few \textmu M ($\pm$0.004\,mM for HbO$_2$, $\pm$0.01\,mM for HHb), about an order of magnitude below those obtained with physically derived pathlengths (up to $\approx$0.06\,mM), as expected from the $1/\bar{L}_p$ scaling of the dMBLL (\cref{fig:pl-comparison}). HbO$_2$ changes are negative over most of the cortex. Water and fat changes reach $-15$ to $+10$\,\% and $-20$ to $+45$\,\%, respectively.

With the gray matter pathlength applied to every pixel, HbO$_2$ changes are positive over most of the cortex, i.e., the sign of the dominant HbO$_2$ change reverses relative to the unit pathlength. A wavelength-independent rescaling could not reverse a sign, but the gray matter pathlength varies by an order of magnitude across the spectrum (\cref{fig:pl-comparison}), and the scattering term of \cref{eq:dmbll} changes with it. The water and fat maps, in contrast, are nearly uniform, with fat changes mostly below 20\,\%, and show little tissue contrast.

The pixelwise pathlengths from Jacques' model and the $\delta$-P1 approximation produce nearly identical maps, consistent with the close agreement of the two pathlength estimates (\cref{fig:pl-comparison}). Compared with the uniform gray matter pathlength, they show more contrast in the water and fat maps. Fat increases by 40-60 percentage points in the region that contains the tumor.

\section{Discussion}
\label{sec:discussion}
\subsection{Pathlength in the MBLL}
\label{sec:discussion-pathlength}
Because the mean pathlength in reflectance geometry varies by an order of magnitude across the spectrum (\cref{sec:results-pathlengths}), a constant pathlength does not merely rescale all concentrations by a common factor. It also changes the relative weight of the wavelengths, and thus of the chromophores, in the fit. This explains why a unit pathlength degrades the forward predictions of the MBLL so strongly, and it can account for changes in the sign and tissue contrast of the in vivo maps, beyond a change of magnitude.

Along the axis of \cref{sec:implicit-pathlength}, each step makes the pathlength more consistent with the tissue state. Tissue-specific pathlengths gave the largest improvement on simulated data, but they make the MBLL dependent on pixel labels, which are rarely available in practice. Pixelwise pathlengths avoid labels by estimating the optical properties of every pixel. The nonlinear models reach self-consistency directly, at the cost of an iterative fit.
As typically applied, the nonlinear models recovered concentrations more accurately than the MBLL on simulated data, and their pathlength adapts to the tissue state without labels.

Among the nonlinear models, Jacques' model offered the best trade-off between accuracy and runtime, computing concentrations for an entire image in under two minutes (\cref{sec:results-helicoid}). Tissue-specific $m$-parameters improved its forward predictions, but not the reconstructed concentrations. The Inverse MC model was the most accurate forward model, but its runtime of about 6\,h per image required sparsifying the wavelengths and limited its reference search on HELICoiD images. Inverse MC approaches that evaluate the absorbance on a grid of $\mu_a$ and $\mu_s$, possibly using scaling relations \cite{Pifferi_1998,graaffCondensedMonteCarlo1993}, may be faster than our interpolation. Alternatively, a neural network trained on Inverse MC reconstructions could replace the NLLS optimization.

\subsection{Limits of Homogeneous Tissue Models}
\label{sec:discussion-homogeneous}
Several factors likely contribute to the failure of all models for blood vessels and to the high fat fractions in gray matter in vivo (\cref{sec:results-helicoid}). Each pixel spectrum is modeled as stemming from a single homogeneous, semi-infinite tissue. For vessel pixels, the surrounding and underlying cortex likely contributes to the spectrum. According to our simulations, light above 700\,nm still travels about 3\,mm on average in blood (\cref{fig:pl-comparison}), so a large fraction of it presumably reaches the cortex below the vessel. Multi-layered nonlinear models \cite{naglicSuitabilityDiffusionApproximation2019,gagnonDoublelayerEstimationIntra2008} or multi-layered MC simulations \cite{fredrikssonInverseMonteCarlo2012} could account for this. The chromophore set may also be incomplete: NADH, FAD \cite{yinSimultaneousDetectionHemodynamics2013} and other cytochromes \cite{Ezhov_2023,Caredda_2024b} could contribute to the spectrum. In the dMBLL, chromophores with constant concentrations cancel in difference spectra (\cref{eq:dmbll}). When nonlinear models are fitted to difference spectra, they do not cancel, so these models may compensate for missing chromophores with excessive concentrations of the included ones. Fat is implausibly high in the nonlinear fits and in the pixelwise dMBLL maps alike. Within 520-900\,nm, fat absorbs weakly and has no strong features below its peak near 930\,nm, so its contribution may be offset by other endmembers.

\section{Conclusion}
\label{sec:conclusion_and_future_work}
In spectral unmixing, the choice of pathlength is not a scaling detail. On simulated data, a constant pathlength strongly degraded forward and backward accuracy, and the step to a tissue-specific, wavelength-dependent pathlength, which can be computed with little effort from MC simulations or the $\delta$-P1 approximation, brought the largest gain. In vivo, changing only the pathlength input altered the magnitude and tissue contrast of the chromophore maps and even the sign of the dominant oxyhemoglobin change, although part of this may stem from the scattering term of the dMBLL variant used. Nonlinear reflectance models make the pathlength self-consistent without tissue labels, but neither approach overcomes the limits of homogeneous tissue models in vivo.

In practice, we recommend (i) not using a unit pathlength for quantitative reflectance hyperspectral imaging, (ii) using tissue-specific, wavelength-dependent pathlengths if the MBLL is used, and (iii) considering nonlinear models such as Jacques' model when tissue labels are unavailable or the tissue state varies strongly across the image.

\section*{Acknowledgment}
This work was supported by the European Union’s Horizon Europe research and innovation programme (Grant No. 101071040) and by the Gemeinnützige Hertie-Stiftung.

\newpage
\appendix
\crefalias{subsection}{appendix}

\subsection{Derivation of \texorpdfstring{$\bar{L}_s$}{Ls} from Monte Carlo Simulations}
\label{sec:derivation_of_scatterlength_from_mc}
An expression for $\bar{L}_s$ cannot be directly obtained from the formulas given in \cref{sec:monte_carlo_simulation_of_light}. Instead, one must consider a more general formula of the perturbation Monte Carlo method. According to \cite{Yao_2018}, perturbing absorption and scattering coefficients by $\delta \mu_a$ and $\delta \mu_s$, leads to perturbed photon weights
\begin{equation}
      \label{eq:perturbation-mc}
      \hat{w} = w(\frac{\mu_s + \delta{\mu}_s}{\mu_s})^s \exp(-\delta \mu_s L_p) \exp(-\delta \mu_a L_p),
\end{equation}
where $w$, $\mu_s$ and $\mu_a$ are the unperturbed photon weight, scattering coefficient and absorption coefficient, respectively. $s$ is the number of scatter events. After setting $\delta \mu_a = 0$ and computing the Taylor approximation $\hat{w}_T$ of $\hat{w}$ in \cref{eq:perturbation-mc} at $\delta \mu_s = 0$, we can obtain
\begin{equation}
      \frac{\partial w}{\partial \mu_s} = \lim_{\delta \mu_s \rightarrow 0} \frac{\hat{w}_T-w}{\delta \mu_s} = w (\frac{s}{\mu_s} - L_p).
\end{equation}
Computing $\frac{\partial A}{\partial \mu_s}$ as $\frac{\partial A}{\partial \mu_s} = \frac{\partial A}{\partial R} \frac{\partial R}{\partial \mu_s}$ leads to \cref{eq:mc-scatterlength}.

\subsection{Expressions of the \texorpdfstring{$\delta$}{delta}-P1 Approximation}
\label{sec:delta-p1-equations}
The terms of the $\delta$-P1 reflectance of \cref{eq:delta-p1-reflectance} are
\begin{equation}
      \label{eq:alpha}
      \alpha = \frac{3\mu_s^*(\mu_t^*+g^*\mu_a)}{\mu_{\text{eff}}^2-(\mu_t^*)^2},
\end{equation}
\begin{equation}
      \label{eq:beta}
      \beta = \frac{-\alpha(1+\mathcal{A}h\mu_t^*) - 3\mathcal{A}hg^*\mu_s^*}{(1+\mathcal{A}h\mu_\text{eff})},
\end{equation}
\begin{equation}
      \label{eq:A}
      \mathcal{A}(n) = -0.13755n^3 + 4.3390n^2-4.90366n + 1.6896,
\end{equation}
\begin{equation}
      h=\frac{2}{3\mu_{\text{tr}}},
\end{equation}
\begin{equation}
      \mu_s^* = \mu_s(1-f_\delta),
\end{equation}
\begin{equation}
      \mu_t^* = \mu_a + \mu_s^*,
\end{equation}
\begin{equation}
      \mu_{\text{tr}} = \mu_a + \mu_s'
\end{equation}
and
\begin{equation}
      \mu_{\text{eff}} = \sqrt{3\mu_a\mu_{\text{tr}}},
\end{equation}
where $n$ is the refractive index. We write the boundary constant as $\mathcal{A}$ to distinguish it from the absorbance $A$.

\subsection{Fitted Parameters of Jacques' Model}
\label{sec:jacques-params}
\begin{figure}[htp]
      \centering
      \includegraphics[width=0.65\textwidth]{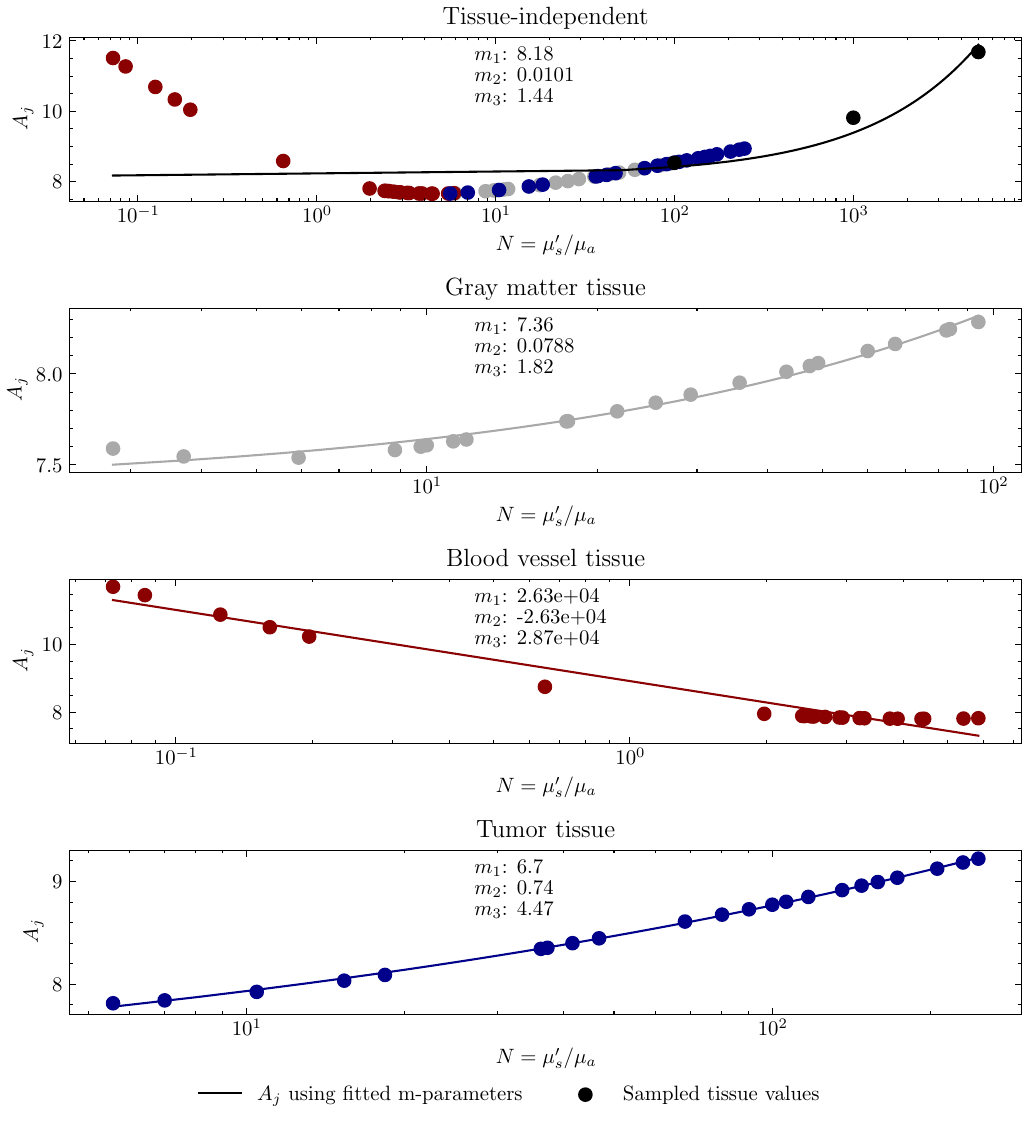}
      \caption{$m$-parameters for Jacques' model and resulting $A_J(N)$-function for different tissue types.}
      \label{fig:jacques-params}
\end{figure}

\Cref{fig:jacques-params} shows the $m$-parameters fitted to the MC-generated $(A_J, N)$ pairs (\cref{sec:methods-nonlinear}) and the resulting $A_J(N)$ functions, for all tissues together (general, top) and for each tissue separately (specific, bottom). The tissue-specific functions fit their sample points better. For blood vessel tissue, however, the fit is degenerate: $m_1 \approx -m_2$ and $m_3$ are of order $10^4$, so that the individual parameters have no physical meaning and deviate strongly from those reported by Jacques (\cref{tab:mparams}). The blood vessel samples cover only a narrow range of $N$, which leaves the three parameters poorly constrained.

\begin{table}[ht]
      \centering
      \caption{$m$-parameters of Jacques' model for refractive index of $n$=1.33, reported in \cite{Jacques_1999}.}
      \label{tab:mparams}
      \pgfplotstabletypeset[
            columns/params/.style={string type},
            col sep=space,
            every head row/.style={output empty row},
      ]{
            params values
            {$m_1$} 6.3744
            {$m_2$} 0.35688
            {$m_3$} 3.4739
      }
\end{table}

\subsection{Additional Results}
\label{ap:additional_results}
\begin{figure}[htp]
      \centering
      \includegraphics[width=0.75\textwidth]{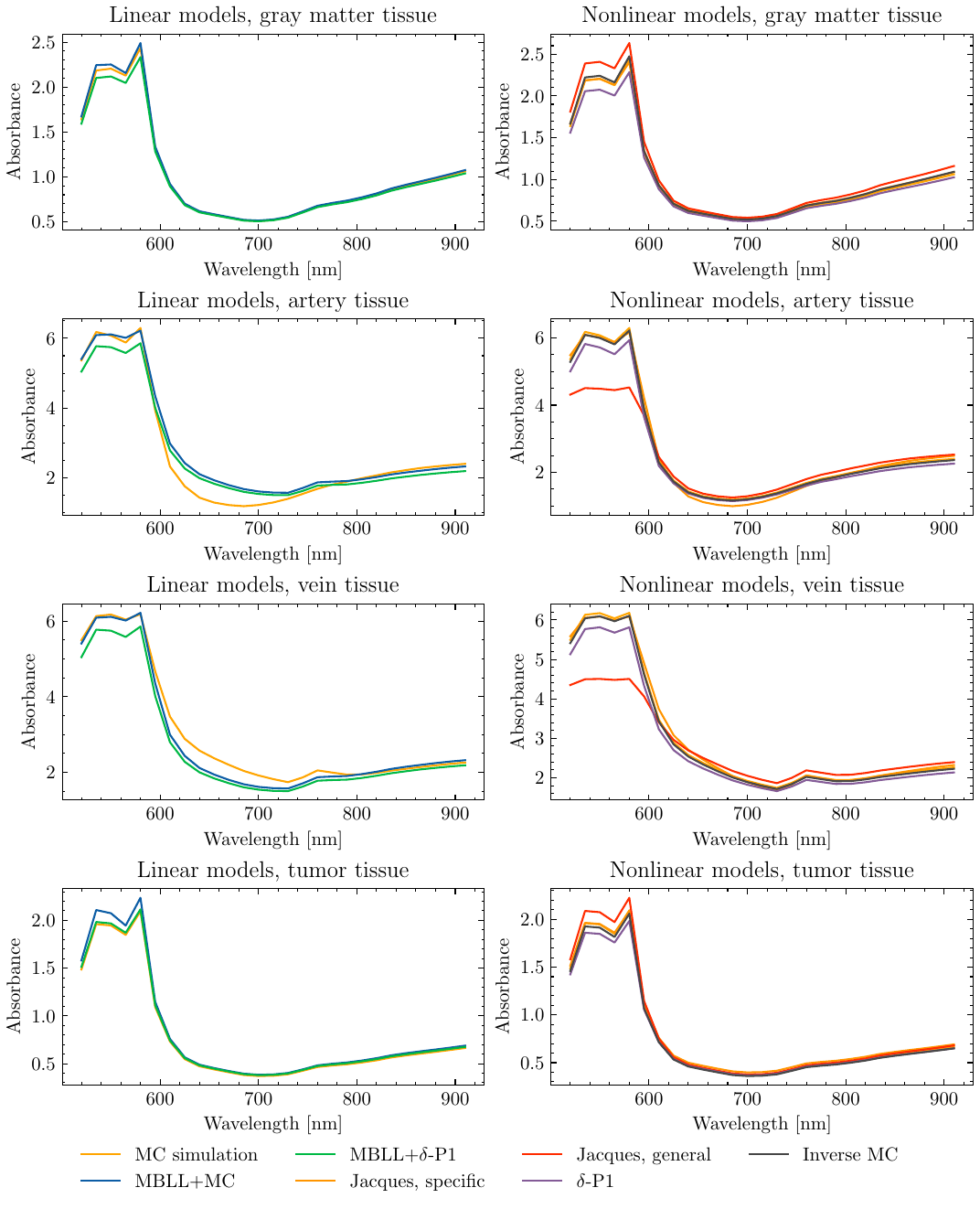}
      \caption{Absorbance spectra predicted by different models for highly perturbed tissue parameters from the simulated dataset.}
      \label{fig:simulated-forward}
\end{figure}

\begin{figure}[htp]
      \centering
      \includegraphics[width=0.75\textwidth]{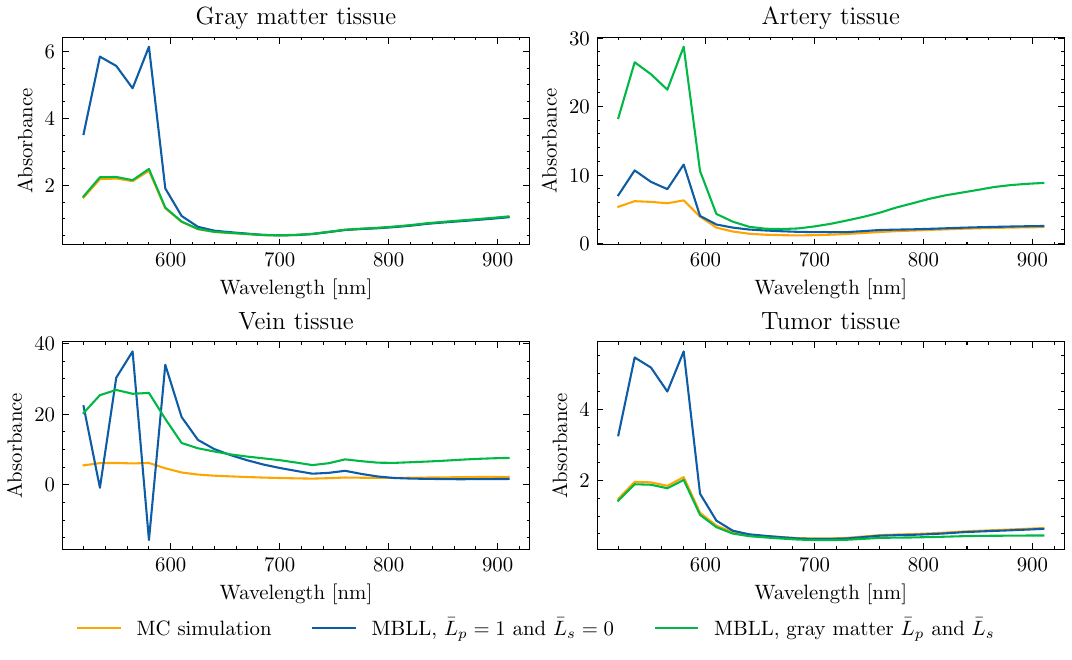}
      \caption{Absorbance spectra predicted by MBLL models using $\bar{L}_p=1, \bar{L}_s=0$ or gray matter values for $\bar{L}_p, \bar{L}_s$ regardless of tissue type. Spectra computed for highly perturbed tissue parameters of simulated dataset.}
      \label{fig:simulated-forward-constant-pl}
\end{figure}

\begin{figure}[htp]
      \centering
      \begin{subfigure}[t]{0.49\textwidth}
            \centering
            \includegraphics[width=\linewidth,height=0.56\textheight,keepaspectratio]{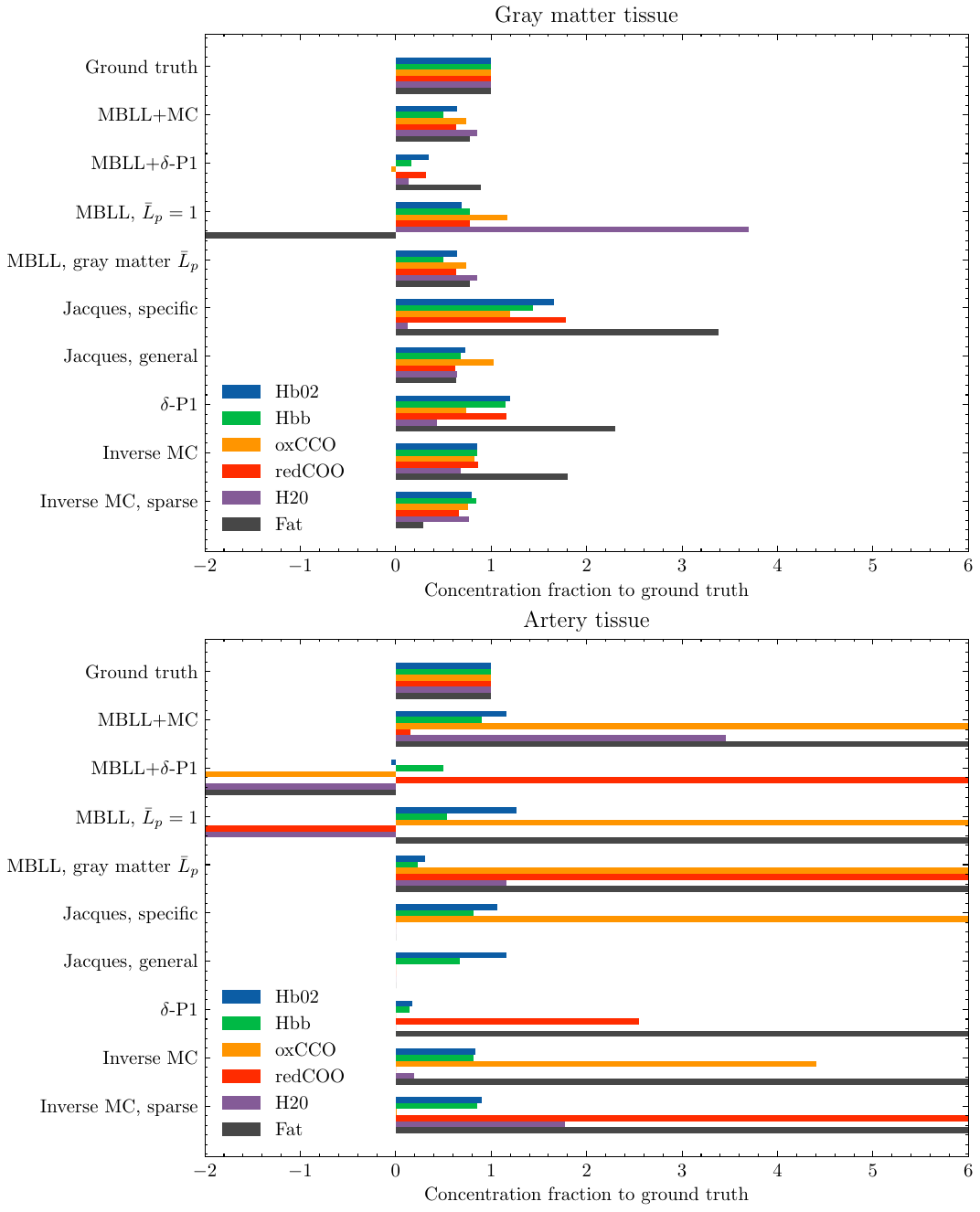}
            \caption{Gray matter and artery.}
            \label{fig:simulated-backward0}
      \end{subfigure}\hfill
      \begin{subfigure}[t]{0.49\textwidth}
            \centering
            \includegraphics[width=\linewidth,height=0.56\textheight,keepaspectratio]{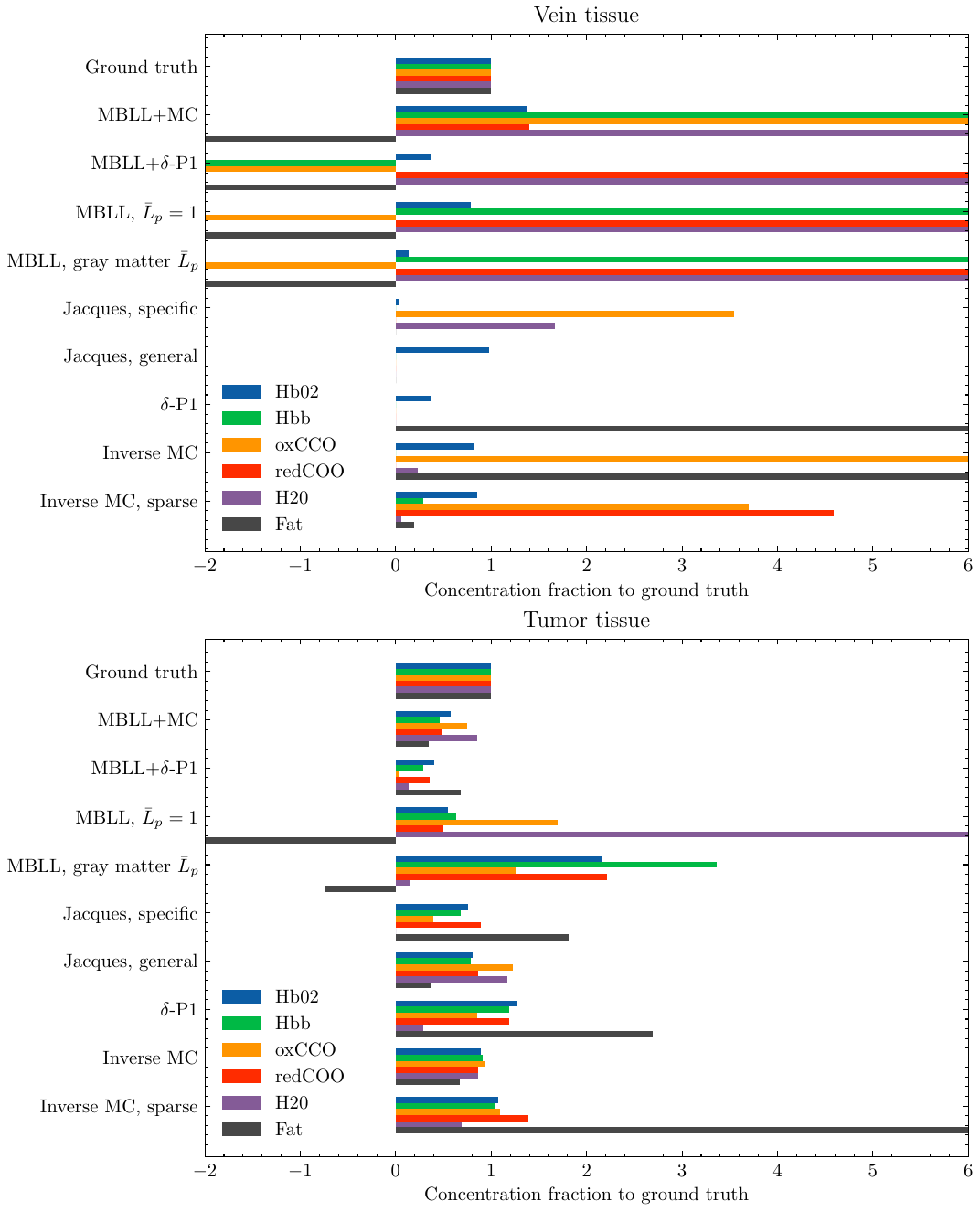}
            \caption{Vein and tumor.}
            \label{fig:simulated-backward1}
      \end{subfigure}
      \caption{Chromophore concentrations computed by different models for simulated absorbance spectra of (a) gray matter and artery and (b) vein and tumor tissue. Concentrations are reported in reference to ground truth.}
      \label{fig:simulated-backward}
\end{figure}

This section lists additional results: on the simulated dataset, forward predictions of all models (\cref{fig:simulated-forward}) and of the MBLL with constant pathlengths (\cref{fig:simulated-forward-constant-pl}) and the concentrations (\cref{fig:simulated-backward}) and scattering parameters (\cref{tab:scatter-values}) reconstructed from simulated absorbance spectra; on HELICoiD, the tissue-averaged concentrations of the nonlinear models.

\begin{table}[ht]
      \centering
      \caption{Scattering parameters computed by different models for highly perturbed absorbance spectrum of the simulated dataset. The MBLL does not estimate $b$. With $\bar{L}_s = 0$, the scattering column of $M$ vanishes and the pseudo-inverse returns $a = 0$, so the entries for $\bar{L}_p = 1$ are not estimates.}
      \label{tab:scatter-values}
      \makebox[\textwidth][c]{
      \begin{filecontents*}{simulated/backward/scatter_values.txt}
Models	a, cortex [cm$^{-1}$]	b, cortex	a, artery [cm$^{-1}$]	b, artery 	a, vein [cm$^{-1}$]	b, vein	a, tumor [cm$^{-1}$]	b, tumor
Ground truth	45.8	3.239	27.0	0.81	27.0	0.81	38.6	1.8619999999999999
MBLL+MC	25.478646883184332		27.84972030729728		35.6193008970759		16.700995049107558	
MBLL, $\bar{L}_p$=1	0.0		0.0		0.0		0.0	
MBLL, gray matter $\bar{L}_p$	25.478646883184332		139.01780339346965		-5.254646608524244		90.1164140831409	
Jacques, specific	75.24938531112637	3.3914838489324595	26.175963615523848	0.6493186399763187	0.8534368168122564	0.25333280952522796	29.127925045911315	1.9434722216879656
Jacques, general	42.20249954138289	3.27132416745786	17.60652144607401	6.221907160542523e-15	18.876585697028503	5.351174008005046e-12	36.86780185446811	1.9042361392221847
{$\delta$}-P1	46.542612920956536	3.3045471293689936	3.0860972202794117	0.3162584120114785	6.993769473533123	0.42913955712506296	42.47044323811768	1.878755698483108
Inverse MC	40.515806362798564	3.2397424128590986	20.982562614083815	0.76345931320267	20.96701382614254	0.7519043735602418	33.09047956967768	1.8707066153986336
Inverse MC, sparse	38.28118182548476	3.2456017634774663	22.121853833693557	0.7112613835431733	21.494200842105034	0.7614030679354443	39.742514271781864	1.8722580119428436
\end{filecontents*}
\pgfplotstabletypeset[
            columns/Models/.style={string type},
            assign column name/.code={%
                  \noexpandarg\StrSubstitute{#1}{cortex}{gray matter}[\tmpcolname]%
                  \pgfkeysalso{/pgfplots/table/column name/.expand once={\tmpcolname}}},
      ]{simulated/backward/scatter_values.txt}}
\end{table}

\begin{figure}[p]
  \centering
  \includegraphics[height=0.56\textheight,keepaspectratio]{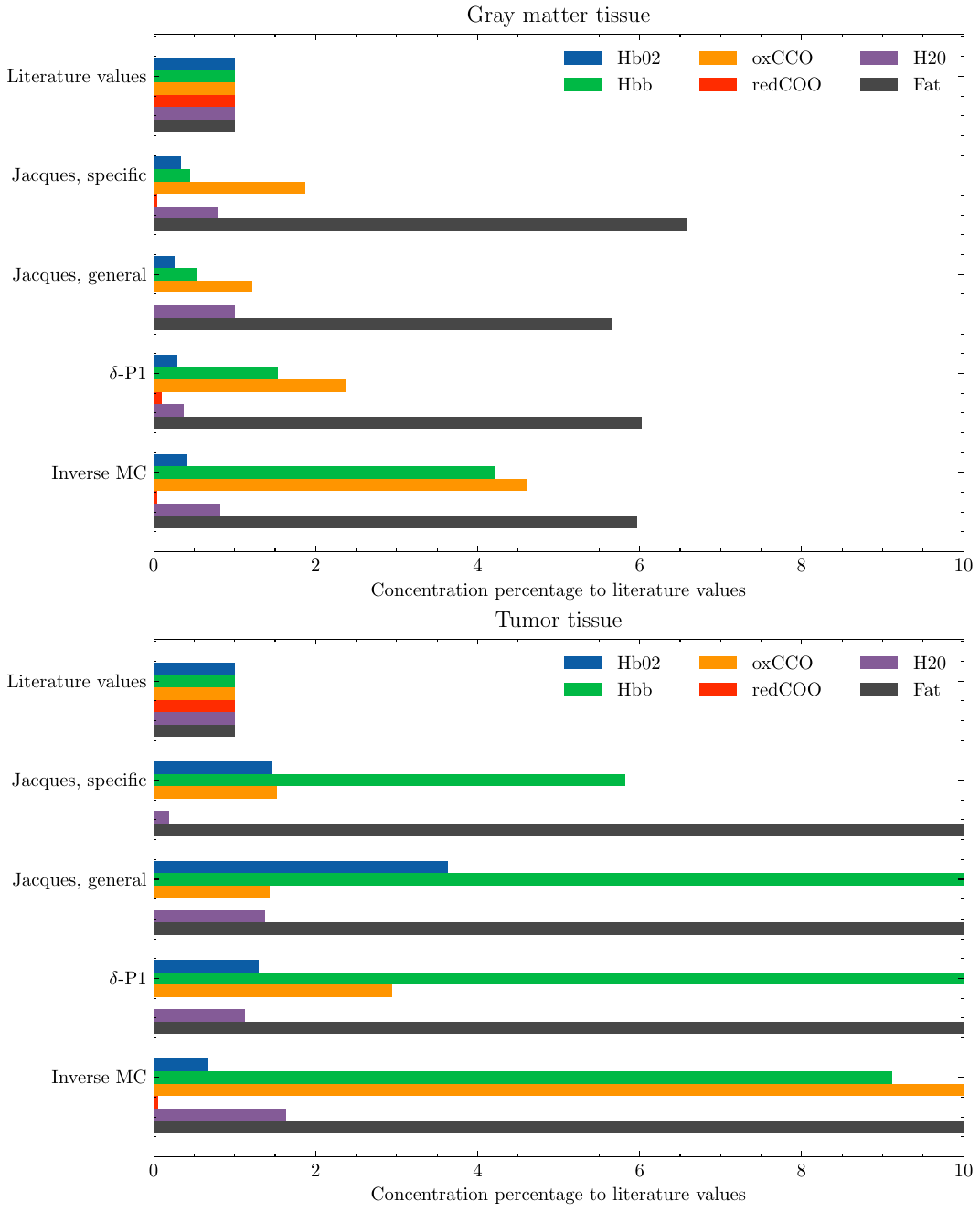}\\[0.5ex]
  \includegraphics[height=0.28\textheight,keepaspectratio]{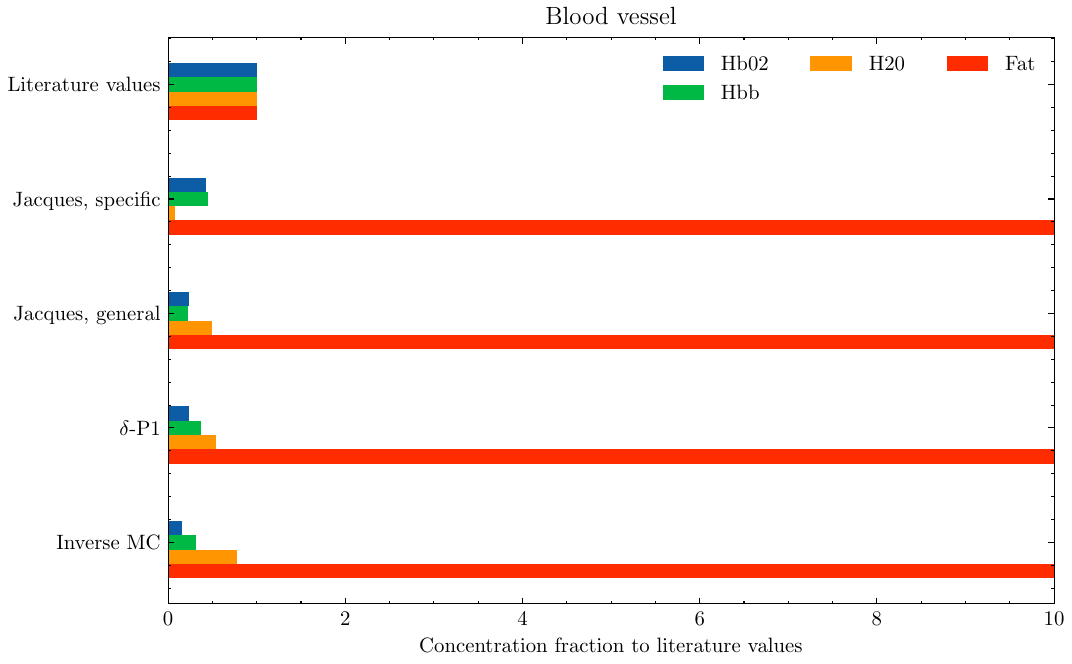}
  \caption{Average chromophore concentrations computed by nonlinear models from
  differential absorbance spectra of gray matter (top), tumor (middle) and blood
  vessel (bottom) pixels, averaged over three HELICoiD images.
  Concentrations are reported relative to the literature values of
  \cref{tab:tissue-literature-values}; bars are clipped at 10.}
  \label{fig:helicoid-barplot_new}
\end{figure}

\clearpage

\bibliographystyle{ieeetr}
\bibliography{references}

\end{document}